\documentclass{ieeeaccess}
\usepackage[utf8]{inputenc}
\usepackage{cite}
\usepackage{amsmath,amssymb,amsfonts}
\usepackage{graphicx}
\usepackage{textcomp}
\usepackage{booktabs}
\usepackage{array}

\DeclareUnicodeCharacter{03BC}{\ensuremath{\mu}}
\DeclareUnicodeCharacter{00B5}{\ensuremath{\mu}}
\DeclareUnicodeCharacter{2212}{\ensuremath{-}}
\DeclareUnicodeCharacter{2248}{\ensuremath{\approx}}
\DeclareUnicodeCharacter{00B0}{\ensuremath{^\circ}}
\DeclareUnicodeCharacter{00D7}{\ensuremath{\times}}
\DeclareUnicodeCharacter{00B2}{\ensuremath{^2}}
\DeclareUnicodeCharacter{00B1}{\ensuremath{\pm}}
\DeclareUnicodeCharacter{00A0}{~}

\gdef\xfigwd{0pt}
\newcommand{\fig}[2]{%
  \IfFileExists{figures/#1.pdf}{\includegraphics[width=#2]{figures/#1.pdf}}%
  {\IfFileExists{../figures/#1.pdf}{\includegraphics[width=#2]{../figures/#1.pdf}}%
  {\fbox{\parbox{#2}{\centering Figure \detokenize{#1} (PDF not found)}}}}}

\pdfmapfile{+utm.map}\pdfmapfile{+uhv.map}\pdfmapfile{+ucr.map}
\begin{document}
\bstctlcite{IEEEexample:BSTcontrol}
\history{Date of publication xxxx 00, 0000, date of current version xxxx 00, 0000.}
\doi{10.1109/ACCESS.2026.DOI}

\title{Capabilities, Limitations and Validation of Physics-Informed Surrogate Models for Electric Vehicle Powertrains From Component to System Level}
\author{\uppercase{Eymen Ipek}\authorrefmark{1,2},
\uppercase{Murat Yilmaz}\authorrefmark{3}, \IEEEmembership{Senior Member, IEEE},
and \uppercase{Mario Hirz}\authorrefmark{1}}
\address[1]{Graz University of Technology, Graz, Austria}
\address[2]{Virtual Vehicle Research GmbH, Graz, Austria}
\address[3]{Department of Electrical Engineering, Istanbul Technical University, \.{I}stanbul, T\"urkiye}
\tfootnote{[Funding statement to be added.]}

\markboth
{E. Ipek \headeretal: Capabilities, Limitations and Validation of Physics-Informed Surrogate Models for EV Powertrains}
{E. Ipek \headeretal: Capabilities, Limitations and Validation of Physics-Informed Surrogate Models for EV Powertrains}

\corresp{Corresponding author: Eymen Ipek (e-mail: eymen.ipek@student.tugraz.at).}

\begin{abstract}
Simulation models of electric vehicle powertrains must be accurate enough for design and validation. They must also be fast enough for drive-cycle simulation, hardware-in-the-loop testing and digital twins. Surrogate models can meet both needs. Physical knowledge can enter a surrogate in three ways. It can enter as physical features or model structure. It can enter as residuals of the governing equations in the training loss. It can also enter as a gray-box model in which a learned term corrects a physical model. This paper is a critical review of 485 studies published from 2017 to 2026. The studies cover surrogates of traction motors, inverters and lithium-ion batteries, and their coupling at system level. The surrogates are sorted into four physics-integration levels. For each component, the review shows what each level can and cannot do. It also checks the evidence behind the results: reference data, validation against measurements, extrapolation tests, real-time use and coupling. Data-driven surrogates are the main tool for the design optimization of traction motors. However, they are mostly trained and tested on finite-element data, and these data are rarely compared with measurements. Physics-informed and hybrid models are common in thermal, loss and battery modeling. They are validated on measurements much more often. Of all studies, 52.6\% are validated on simulation data only, 7.0\% test extrapolation and 3.9\% run on embedded or hardware-in-the-loop targets. Few studies compare sampling plans or ways to split the data. The inverter is the least studied component. No study measures how the errors of component surrogates spread through a coupled powertrain model. The review gives recommendations for reporting and lists open research challenges. It also outlines a procedure to select validated component surrogates for system-level digital twins with several objectives.

\end{abstract}


\titlepgskip=-15pt

\maketitle

\section{Introduction}\label{sec:intro}

A battery electric vehicle has three main power components in its electric drive: the lithium-ion battery, the traction inverter and the traction motor. Each of them has its own controller. Today, these components are developed more and more in simulation. The design is fixed long before the first prototype exists. The full powertrain is tested in simulation and on hardware-in-the-loop (HiL) benches. Real-time simulation is already used for validation in early development \cite{bai2020artificial}. Digital twins are expected to follow the product during its use \cite{tao2019digital,rasheed2020digital}. This kind of virtual validation needs models that are close enough to the real system. A recent systematic review of powertrain drivability found that there is still no standard way to show this \cite{access2023virtual}. The prediction of driving range also depends on component models that describe losses and energy flows \cite{access2023range}.

All of these tasks face the same conflict (Fig.~\ref{fig:ladder}). Each component can be modeled at several levels of detail. The most detailed models are finite-element (FEM) field models of the machine. For the inverter, they are circuit (SPICE) models of the switching devices. For the cell, they are pseudo-two-dimensional (P2D) electrochemical models. These models are accurate within their assumptions. However, they are slow and need a lot of computing power \cite{li2025review,li2017detailed,rizvi2024multiscale}. A design optimization needs thousands of model runs. A drive-cycle simulation covers the whole vehicle, and a HiL target must run in real time. Detailed models are too slow for these tasks \cite{lei2017review,bai2020artificial}. Reduced physical models are fast. Examples are flux-linkage maps, lumped-parameter thermal networks (LPTNs), averaged switch models and equivalent circuit models (ECMs) \cite{scheer2022fpga,mehta2024mathematical}. However, a reduced model is only accurate for the parameters and operating conditions for which it was built and identified \cite{benner2015survey}.

\begin{figure*}[!t]
  \centering
  \fig{own/F01_fidelity_ladder}{\textwidth}
  \caption{Model-fidelity ladder of the three powertrain components. Detailed reference models are reduced to simpler physical models and to surrogates. These are then coupled at system level.}
  \label{fig:ladder}
\end{figure*}

Surrogate models help to solve this conflict. A surrogate replaces an expensive model, or an expensive measurement, with a cheap approximation \cite{queipo2005surrogate,forrester2008engineering}. Purely data-driven surrogates learn an input-output map from samples. Examples are Kriging, neural networks and polynomial response surfaces \cite{simpson2001metamodels}. These surrogates have no physical structure. For this reason, they need many samples. They give no guarantee outside the sampled range, and they can break conservation laws \cite{willard2022integrating}. Physics-informed machine learning combines data with knowledge of the governing equations \cite{karniadakis2021physics}. In a powertrain surrogate, this knowledge can enter in three ways. It can enter through physical features or model structure. It can enter through the residuals of the governing equations in the training loss \cite{raissi2019physics}. It can also enter through a gray-box model, in which a learned term corrects a physical model \cite{willard2022integrating}. These options should need less data, extrapolate better and be easier to interpret \cite{karniadakis2021physics,willard2022integrating}. These are the properties that are needed when component surrogates are coupled into a system model.

A surrogate is only useful if it reproduces the real component. It is not enough that it reproduces its training data. This question is not new. A review of models for traction machines found that few studies compared simulations with measurements at all. The torque errors between tests and simulations were often 10\% or more. Differences of about 5\% needed careful modeling of saturation and losses \cite{yilmaz2015limitations}. The same review found that many authors treat FEM results as final. For surrogates, the problem is even larger. They are usually trained on such reference models, so they take over the errors of these models. A review of powertrain surrogates must therefore ask more than which methods are used. It must also ask three questions. Against what are the surrogates validated? How far outside their training data are they tested? Are they ready for coupling and real-time use?

\subsection{Earlier Reviews}
Several earlier reviews cover parts of this field. Each of them covers only one component or one class of methods (Table~\ref{tab:reviews}).
\begin{itemize}
  \item Four reviews deal with electrical machines. Lei \emph{et al.}~\cite{lei2017review} reviewed the design optimization of machines. They covered analysis models, algorithms, and multidisciplinary and robust six-sigma methods. Dineva \emph{et al.}~\cite{dineva2019review} sorted soft-computing methods for the design and control of rotating machines into a taxonomy. Li \emph{et al.}~\cite{li2025review} surveyed statistical, machine-learning and deep-learning models for the design and analysis of electromagnetic devices. Mao \emph{et al.}~\cite{mao2026review} compared direct and surrogate-assisted multi-objective optimization of permanent-magnet synchronous machines (PMSMs).
  \item Six reviews deal with batteries. Aishwarya \emph{et al.}~\cite{aishwarya2021modeling} compared electrochemical, equivalent-circuit and other cell models for EV use. They listed the advantages and drawbacks of each model. Tamilselvi \emph{et al.}~\cite{tamilselvi2021review} discussed black-box and gray-box battery models and evolutionary methods for parameter identification. Ji \emph{et al.}~\cite{ji2024review} compared mechanism-based and data-driven battery models. They also described how the two types could be combined. Mehta and Gupta~\cite{mehta2024mathematical} summarized physics-based, reduced, equivalent-circuit and data-driven models at cell level. These models cover electrochemical, thermal and aging behavior. Rizvi \emph{et al.}~\cite{rizvi2024multiscale} reviewed model order reduction across scales and physical domains for automotive cells. They proposed to reduce all scales together before they are coupled. Du and Lu~\cite{zdu2025physics} surveyed physics-informed neural networks (PINNs) for the thermal management of electronics and batteries, from cell to system.
  \item Four reviews deal with the vehicle level. Chen \emph{et al.}~\cite{chen2021review} classified energy-consumption models of electric vehicles by influencing factors, scale and method. They noted a shift toward trip-level machine-learning models that are trained on large real-world datasets. Di Martino \emph{et al.}~\cite{martino2022strategies} linked the choice of a consumption model to the available data and to the required result. Hua \emph{et al.}~\cite{hua2025survey} surveyed dynamic and quasi-steady consumption models for combustion, hybrid and electric vehicles. They covered both component and vehicle level. Adel and Hassan~\cite{adel2025modeling} compared electrochemical, electrical and data-driven models of powertrain components. They compared accuracy, computing cost and fitness for design and control.
  \item One review deals with methods. Shvetsov \emph{et al.}~\cite{shvetsov2026comprehensive} surveyed PINN methods and their use in electric drives, electromagnetics and power systems.
\end{itemize}

\begin{table*}[!t]\centering\scriptsize
\caption{Earlier reviews and their coverage of the powertrain components (M: motor, I: inverter, B: battery, S: system level).}\label{tab:reviews}
\begin{tabular}{@{}p{1.0cm}p{0.6cm}p{0.3cm}p{0.3cm}p{0.3cm}p{0.3cm}p{12.6cm}@{}}
\toprule
Ref. & Year & M & I & B & S & Focus \\
\midrule
\cite{lei2017review} & 2017 & \checkmark &  &  &  & Review of electrical machine design optimisation methods including analysis models, algorithms, multidisciplinary and robust (six-sigma) strategies. \\
\cite{dineva2019review} & 2019 & \checkmark &  &  &  & Review of soft computing techniques applied to the design and control of rotating machines, with a taxonomy of applications. \\
\cite{aishwarya2021modeling} & 2021 &  &  & \checkmark &  & Overview of lithium-ion battery model types for EV applications comparing advantages, disadvantages and uses of electrochemical, equivalent-circuit and related models. \\
\cite{chen2021review} & 2021 &  &  &  & \checkmark & Review of EV energy consumption models by influencing factors, modelling scale and methodology (data-driven versus rule-based), noting a trend towards trip-level machine-learning models on large real-world datasets. \\
\cite{tamilselvi2021review} & 2021 &  &  & \checkmark &  & Review of black-box and grey-box Li-ion battery modelling, including machine-learning approaches and evolutionary parameter extraction for battery management. \\
\cite{martino2022strategies} & 2022 &  &  &  & \checkmark & Review of strategies for modelling EV energy consumption that relates the choice of algorithm to the available data and the required type of result. \\
\cite{ji2024review} & 2024 &  &  & \checkmark &  & Review contrasting mechanism-based and data-driven lithium-ion battery models and outlining prospects for mechanism-data hybrid modelling. \\
\cite{mehta2024mathematical} & 2024 &  &  & \checkmark &  & Review of physics-based, reduced, equivalent-circuit and data-driven models of electrochemical, thermal and degradation behaviour in Li-ion cells. \\
\cite{rizvi2024multiscale} & 2024 &  &  & \checkmark &  & Review of multiscale-multidomain model order reduction for automotive Li-ion batteries, proposing simultaneous reduction across scales followed by coupling. \\
\cite{adel2025modeling} & 2025 &  &  & \checkmark & \checkmark & Review comparing electrochemical, mathematical, electrical and data-driven EV powertrain component models by accuracy, cost and relevance to design and control. \\
\cite{hua2025survey} & 2025 &  &  &  & \checkmark & Survey of dynamic and quasi-steady vehicle energy consumption models at component and vehicle level for ICE, hybrid and electric vehicles. \\
\cite{li2025review} & 2025 & \checkmark &  &  &  & Review of statistical, machine-learning and deep-learning data-driven models for design and analysis of electromagnetic devices including motors. \\
\cite{zdu2025physics} & 2025 &  &  & \checkmark &  & Review of physics-informed neural networks for electronics and battery thermal management from cell to system scale, covering PINN variants, training strategies and open challenges. \\
\cite{mao2026review} & 2026 & \checkmark &  &  &  & Review of direct and surrogate-model-based multi-objective optimisation strategies for PMSMs. \\
\cite{shvetsov2026comprehensive} & 2026 & \checkmark &  &  & \checkmark & Survey of PINN methodology and applications in electric drives, electromagnetics and power systems. \\
\midrule
This review & 2026 & \checkmark & \checkmark & \checkmark & \checkmark & Critical review of data-driven, physics-guided, physics-informed and hybrid surrogates of motors, inverters, batteries and their system-level coupling, organized by physics-integration level, with emphasis on reference data, validation against measurements, extrapolation, deployment and coupling. \\
\bottomrule
\end{tabular}
\end{table*}

These reviews share three limits. First, none of them covers the inverter. However, the inverter links the battery and the machine through its losses and junction temperatures. Second, they describe which methods exist, but they do not compare the surrogates by the evidence behind them. This evidence includes the reference data used for training, validation against measurements, tests outside the training range and real-time use. Third, they treat each component alone. They do not ask how component surrogates behave when they are coupled at system level.

\subsection{Scope and Contributions}
This review covers surrogates of traction motors, inverters and lithium-ion batteries, and their coupling at system level. It includes data-driven, physics-guided, physics-informed and hybrid surrogates. It covers studies published from 2017 to 2026. Section~\ref{sec:method} gives the reasons for this period. State estimation, health prognostics, fault diagnosis and energy management are not included. The analysis is based on a systematic search that found 485 relevant studies. All of them are used in the quantitative results. The studies that say most about physics integration, validation, deployment or coupling are discussed one by one. The contributions are:
\begin{itemize}
  \item a classification of surrogates into four physics-integration levels, with their capabilities and limits for powertrain modeling, and a clear distinction between surrogate models and reduced-order models (Section~\ref{sec:approaches});
  \item a critical analysis of motor, inverter and battery surrogates, sorted by modeling approach and summarized in comparison tables (Sections~\ref{sec:motor}--\ref{sec:battery});
  \item a comparison of surrogate errors against reference models and against measurements, and an analysis of how training data are sampled and how test data are kept apart from them (Section~\ref{sec:agreement});
  \item an analysis of how component surrogates are coupled in system simulation, digital twins and HiL testing, and of the missing study of error propagation (Section~\ref{sec:system});
  \item research trends and open challenges, based on the coded evidence (Section~\ref{sec:trends}).
\end{itemize}

The paper is organized as follows. Section~\ref{sec:method} summarizes the review method. Section~\ref{sec:approaches} defines the physics-integration levels and discusses what they can and cannot do. Sections~\ref{sec:motor}, \ref{sec:inverter} and~\ref{sec:battery} review the component surrogates. Section~\ref{sec:agreement} compares surrogate results with reference and measured data. Section~\ref{sec:system} covers system-level coupling, digital twins and HiL. Section~\ref{sec:trends} lists research trends and challenges. Section~\ref{sec:conclusion} concludes the paper.

\section{Review Methodology}\label{sec:method}

\subsection{Search and Selection}
The literature was searched on 17 November 2026 in IEEE Xplore, Scopus, ScienceDirect and Google Scholar (through Publish or Perish). All queries combine three blocks of terms. The first block covers physics-informed and surrogate models. The second block limits the search to electric or electrified vehicles. The third block names one component class (motor, inverter, battery or system). The main Scopus query searched title, abstract and keywords for
\begin{quote}\small
("physics-informed" OR "physics-guided" OR "physics-constrained" OR pinn OR "hybrid model*" OR "grey-box" OR "gray-box" OR "surrogate model*" OR "reduced-order model*") AND ("electric vehicle*" OR "electrified vehicle*" OR "electric drive*" OR powertrain* OR traction) AND (pmsm OR "permanent magnet" OR "axial flux" OR "electric machine*" OR inverter* OR "power electronic*" OR "lithium-ion" OR "battery pack*" OR "battery cell*" OR powertrain* OR drivetrain* OR "digital twin*" OR "hardware-in-the-loop"),
\end{quote}
limited to journal articles, conference papers and reviews in English from 2017 to 2026. The other databases used the same blocks in their own syntax. Table~\ref{tab:criteria} lists the criteria for inclusion and exclusion.

\begin{table}[!t]\centering\scriptsize
\caption{Eligibility criteria.}\label{tab:criteria}
\begin{tabular}{@{}p{1.5cm}p{6.7cm}@{}}
\toprule
Criterion & Definition \\
\midrule
Subject & Data-driven, physics-guided, physics-informed, hybrid or reduced-order surrogate of a traction motor, an inverter or power-electronic stage, a lithium-ion battery (cell to pack), or of their coupling at system level \\
Application & Automotive, or a method that transfers directly to automotive powertrains \\
Period & 2017--2026 \\
Type & Peer-reviewed journal article, conference paper or review in English \\
Excluded & State estimation (SoC, SoH, RUL), prognostics and fault diagnosis, energy management and control, non-automotive applications, theses and preprints \\
\bottomrule
\end{tabular}
\end{table}

Fig.~\ref{fig:prisma} shows the selection flow. The databases returned 2955 records. First, 657 duplicates were removed. Two records were duplicates if they had the same DOI. They were also duplicates if their normalized titles had a Levenshtein ratio of at least 0.95 and their years differed by one year or less. Next, 172 records were removed because they were outside the period or of the wrong type. The remaining 2126 records were screened on title and abstract, and 1640 of them were excluded. Most of them dealt with control and energy management, with state and lifetime estimation, or with components outside the scope. Full texts were sought for 122 priority records. After reading, 18 records were excluded, mostly theses and preprints. A further 52 records came from three other sources: expert suggestions, the publication list of a research group and backward citation searching. This search used the reference lists of seven related reviews in IEEE Access \cite{access2023virtual,access2023range,access2023ship,access2022hybrid,access2024ems,access2024fcev,access2026dtc}. Twenty-three of these records were included. This gives 485 studies in total.

\begin{figure*}[!t]
  \centering
  \fig{own/A1_prisma}{\textwidth}
  \caption{Flow of records through identification, screening and inclusion (PRISMA 2020 layout). The route via other methods is shown on the right.}
  \label{fig:prisma}
\end{figure*}

\subsection{Choice of the Publication Period}
The review covers the years 2017 to 2026 for four reasons. First, deep learning became a common tool in engineering only after its breakthrough results in the first half of the 2010s \cite{lecun2015deep}. Second, the physics-informed neural network in its current form first appeared as preprints in 2017 and in a journal in 2019 \cite{raissi2019physics}. Since then, physics-informed machine learning has grown into a field of its own \cite{karniadakis2021physics,willard2022integrating}. Third, much more data is now available, both from simulation and from vehicles. Energy-consumption models of electric vehicles have moved toward machine-learning models that are trained on large real-world datasets \cite{chen2021review}. Digital twins have also become a common goal in industry \cite{tao2019digital}. Fourth, the earlier reviews of machine modeling and design optimization cover the literature up to about 2015--2017 \cite{yilmaz2015limitations,lei2017review}. A start in 2017 avoids repeating them. The included studies support this choice. Only 10 of the 485 studies appeared in 2017, compared with 109 in 2025. In total, 314 studies (64.7\%) were published in 2024 or later. The first physics-informed (M2) studies appeared in 2022. The search was run in November 2026, so the year 2026 is not complete.

\subsection{Coding and Analysis}
Every study was coded with the scheme in Table~\ref{tab:scheme}. Section~\ref{sec:approaches} defines the physics-integration levels M0--M3. Coding was first based on title and abstract. Then 118 studies were coded again from the full text. These were mainly studies on physics-informed or hybrid modeling, coupling, HiL or embedded deployment. Six studies could only be coded from their title. Reported metrics were stored as given in the source. Fields that could not be found were coded as not reported. In addition, the titles, abstracts and keywords of all studies were searched for two kinds of terms. The first kind describes the sampling plan (design of experiments). The second kind describes how training and test data are kept apart (Section~\ref{sec:agreement}). All counts, shares and data figures in this paper refer to the full set of 485 studies.

\begin{table}[!t]\centering\scriptsize
\caption{Coding scheme applied to every included study.}\label{tab:scheme}
\begin{tabular}{@{}p{1.6cm}p{6.6cm}@{}}
\toprule
Field & Values \\
\midrule
Component & Motor, inverter, battery, system (multi-label) \\
Physics level & M0 data-driven; M1 physics-guided features or structure; M2 physics-informed loss; M3 hybrid or gray-box (Section~\ref{sec:approaches}) \\
Model family & MLP, CNN, LSTM/GRU, Transformer, GP/Kriging, RBF, PCE, ROM/POD, KAN, response surface, SVR, tree ensemble, thermal network/ECM, analytical/MEC hybrid, other \\
Reference data & FEM/CFD, circuit simulation, electrochemical model, equivalent circuit, test bench, vehicle \\
Validation & Simulation only, measured, both \\
Deployment & D0 offline; D1 real-time capable (inference time reported); D2 embedded, HiL or FMU execution \\
Extrapolation & Explicit test outside the training range reported (yes/no) \\
Coupling & None, component pair, full powertrain \\
Selection & Surrogate selected by trade-off of accuracy, cost, data or latency (yes/no) \\
Metrics & As reported, with numbers only when stated in the source \\
\bottomrule
\end{tabular}
\end{table}

The text does not discuss every study. As a critical review, it focuses on the 267 studies that say most about physics integration and evidence. They include all reviews, all physics-informed and hybrid surrogates (M2 and M3) and all inverter studies. They also include all studies with embedded or HiL deployment, an extrapolation test or a coupling of components. They also include the studies that were read in full and validated on measurements. Finally, they include typical examples of the large group of FEM-based surrogates for design optimization. The other 218 studies are listed with their codes in the supplementary material.

\section{Surrogate Modeling Approaches: Capabilities and Limitations}\label{sec:approaches}

\subsection{Surrogate Models and Reduced-Order Models}\label{sec:surr-rom}
The terms \emph{surrogate model} and \emph{reduced-order model} (ROM) are often used as if they meant the same thing. They do not. A surrogate model, also called a metamodel, approximates the response of a detailed model or an experiment. It is much cheaper to run than the model it replaces \cite{queipo2005surrogate,forrester2008engineering}. In the classical sense, a surrogate is built from samples of inputs and outputs. It treats the reference model as a black box. It predicts only the quantities of interest, for example torque, losses or a temperature \cite{simpson2001metamodels}. It does not need the equations of the reference model, and its internal states have no physical meaning.

A ROM, in contrast, is derived from the governing equations of the full model. Projection methods project these equations onto a small basis. Examples are proper orthogonal decomposition (POD) and Krylov methods \cite{benner2015survey}. The ROM therefore keeps the structure of the original dynamic system. It has states and can be used for transient simulation. For some methods, error bounds can be given. However, a ROM can only be built if the equations or operators of the full model are known. It is also only accurate for the parameters and inputs that its basis covers \cite{benner2015survey}.

For this reason, reviews of surrogate modeling treat ROMs as one kind of surrogate. Razavi \emph{et al.} use two families. Response-surface surrogates are statistical or empirical models of the detailed response. Lower-fidelity physical surrogates are simplified models of the original system \cite{razavi2012review}. Asher \emph{et al.} use three groups: data-driven, projection-based, and hierarchical or multifidelity surrogates \cite{asher2015review}. This review follows this broad view. The term \emph{surrogate} covers every model that replaces an expensive reference model or measurement. The term \emph{ROM} is used only for models that are derived by reducing a physical model. Examples are projection-based ROMs and lumped networks identified from field solutions. In the powertrain literature, the term ROM is sometimes also used for learned models that only replace a simulation block. An example is a deep-learning ROM of a battery model \cite{vernekar2026simplified}. This review classifies such models by their structure and not by their name. Table~\ref{tab:surr-rom} summarizes the differences.

\begin{table}[!t]\centering\scriptsize
\caption{Data-driven surrogate models and projection-based reduced-order models.}\label{tab:surr-rom}
\begin{tabular}{@{}p{1.8cm}p{2.9cm}p{2.9cm}@{}}
\toprule
 & Data-driven surrogate & Projection-based ROM \\
\midrule
Built from & input-output samples & governing equations of the full model \\
Access to the reference model & not needed (black box) & needed (operators, snapshots) \\
Output & quantities of interest & physical states and fields \\
Dynamics & static map, or learned dynamics & keeps the state-space structure \\
Valid range & sampled input range & range covered by the reduced basis \\
Typical examples & Kriging, neural networks, response surfaces & POD-Galerkin, Krylov, balanced truncation \\
Level in this review & mostly M0 & M1 \\
\bottomrule
\end{tabular}
\end{table}

\subsection{Physics-Integration Levels}
Let $x$ be the inputs of a component model, such as design parameters, an operating point or a time series of inputs. Let $y$ be the quantity of interest. A surrogate $\hat y$ replaces the reference model or the measurement. This review uses four levels at which physical knowledge enters the surrogate:
\begin{align}
\text{M0:}\quad & \hat y = g_{\theta}(x), \label{eq:m0}\\
\text{M1:}\quad & \hat y = g_{\theta}\bigl(\phi(x)\bigr), \label{eq:m1}\\ & \quad \phi\text{: physics-derived features or structure}, \nonumber\\
\text{M2:}\quad & \min_{\theta}\; \mathcal{L} = \mathcal{L}_{\mathrm{data}} \nonumber\\ & \quad + \lambda_r \,\bigl\lVert \mathcal{R}(\hat y, x)\bigr\rVert_2^2 + \lambda_b\, \mathcal{L}_{\mathrm{BC/IC}}, \label{eq:m2}\\
\text{M3:}\quad & \hat y = f_{\mathrm{phys}}(x;\theta_p) + g_{\theta_n}(x) \label{eq:m3}\\ & \quad \text{(or a serial or parallel gray-box composition)}. \nonumber
\end{align}
At level M0, the map $g_\theta$ is learned from data alone. At level M1, physics shapes the inputs or the structure of the model. Examples are dimensionless groups, lumped thermal networks, projection-based ROMs and network structures that follow the equations of the device. At level M2, the residual $\mathcal{R}$ of the governing equations is added to the training loss with the weight $\lambda_r$. The boundary and initial conditions are added with the weight $\lambda_b$. This is the idea of the PINN \cite{raissi2019physics}. At level M3, a physical model $f_{\mathrm{phys}}$ with parameters $\theta_p$ is combined with a learned part $g_{\theta_n}$. The learned part is usually an additive residual or a learned map of physical parameters. Projection-based ROMs and lumped networks derived from field solutions belong to M1. Their structure comes from the physics, but their coefficients are fitted to reference data. Fig.~\ref{fig:levels} shows the four structures. For each level, it also shows the most common model families and reference data. Table~\ref{tab:levels} compares the capabilities and limits of the levels.

\begin{figure*}[!t]
  \centering
  \fig{own/F03_levels}{\textwidth}
  \caption{Structure of the four physics-integration levels. For each level, the figure gives the number of included studies, the most common model families, the most common reference data and the number of studies validated on measurements (multi-label counts).}
  \label{fig:levels}
\end{figure*}

\begin{table*}[!t]\centering\scriptsize
\caption{Capabilities and limitations of the physics-integration levels. The lower part gives the number (share) of the 485 included studies at each level.}\label{tab:levels}
\begin{tabular}{@{}p{2.3cm}p{3.5cm}p{3.5cm}p{3.5cm}p{3.5cm}@{}}
\toprule
 & M0 data-driven & M1 physics-guided & M2 physics-informed loss & M3 hybrid / gray-box \\
\midrule
Physical knowledge & None & Features, scaling or model structure & Governing equations, boundary and initial conditions in the loss & Physical model with learned correction or parameters \\
Main capabilities & Simple to build; any input-output map; fast inference & Fewer samples; interpretable structure; ROMs and networks with physical states & Consistency with governing equations; field outputs; training with sparse data & Keeps the physical model; learns effects that it misses; physical part limits behavior outside the data \\
Main limitations & Many samples; no guarantee outside sampled range; may violate conservation laws & Structure must be derived for each device; accuracy limited by reduction & Training with several loss terms is difficult; weights must be tuned; equations must be known & Needs a working physical model; learned term may hide model errors \\
Typical uses & Design optimization on FEM samples & Real-time thermal and field models & Thermal fields, machine and cell dynamics & Thermal, loss and energy models identified on measurements \\
\midrule
Studies & 216 & 137 & 48 & 84 \\
FEM as reference & 143 (66\%) & 77 (56\%) & 10 (21\%) & 18 (21\%) \\
Measured validation & 67 (31\%) & 58 (42\%) & 31 (65\%) & 61 (73\%) \\
Extrapolation test & 8 (4\%) & 9 (7\%) & 8 (17\%) & 9 (11\%) \\
Real time (D1, D2) & 22 (10\%) & 44 (32\%) & 23 (48\%) & 37 (44\%) \\
\bottomrule
\end{tabular}
\end{table*}

\subsection{Data-Driven Surrogates (M0)}
Data-driven surrogates are the largest group, with 216 of the 485 studies. Multilayer perceptrons (MLPs), Kriging and polynomial response surfaces are the most common methods. Two thirds of these studies use FEM results as training and reference data. The main strength of M0 models is that they are general. The same steps of sampling, fitting and validation work for any input-output map, and the model runs fast. The weaknesses come from the same property. The number of samples grows quickly with the number of inputs. Nothing limits the prediction outside the sampled range. Physical laws, such as the energy balance, are not enforced.

A further weakness concerns the evidence. In many studies, FEM is both the source of the training data and the validation reference. The reported error then shows how well the surrogate interpolates the FEM model. It does not show how well it predicts the real machine. Only 31\% of the M0 studies are validated on measurements. Only eight report a clear test outside the training range. This is acceptable for design optimization, because the optimum is usually checked again with FEM and often with a prototype. It is not acceptable for surrogates that will be reused in system simulation.

\subsection{Physics-Guided Surrogates (M1)}
Physics-guided surrogates take their structure or their features from the physics. Most models at this level are projection-based ROMs, lumped-parameter thermal networks, equivalent circuits and hybrids of analytical or magnetic-equivalent-circuit models. Their strength is that they are fast and that their states can be interpreted. For example, Scheer \emph{et al.}~\cite{scheer2022fpga} built a spatial-harmonics PMSM model with inverse flux maps from FEA, an iron-loss resistor and a temperature correction. They ran it on an FPGA for HiL testing. Such models need fewer samples than M0 models, because the structure already describes much of the behavior. Their states keep a physical meaning. This makes coupling with other models easier.

There are two limits. First, the structure must be derived for each device. This needs expert work and ties the model to one topology. Second, the reduction itself limits the accuracy. A lumped network cannot show a hot spot that lies between its nodes. A ROM cannot show a field pattern that is not in its snapshots. With 42\% measured validation, the evidence for M1 is better than for M0. However, most of these models are still compared only with the detailed model from which they were reduced.

\subsection{Physics-Informed Surrogates (M2)}
Physics-informed surrogates penalize the residual of the governing equations during training. The network is almost always an MLP. These models agree with the governing equations, and they can predict fields and dynamic states. They can also be trained with few labeled data. Several machine studies show the range of uses. Sauerland \emph{et al.}~\cite{sauerland2022tn} studied real-time temperature estimation of an oil-cooled PMSM. They compared a spatially resolved LPTN, an FE-derived ROM, a purely data-driven model and a PINN against experiments. Almomani \emph{et al.}~\cite{almomani2025computationally} estimated the $d$- and $q$-axis flux linkages of strongly anisotropic PMa-SynRMs with a PINN. The PINN needed fewer FEA samples than a normal network.

The limits are practical. The loss combines terms of very different size. The weights $\lambda_r$ and $\lambda_b$ must therefore be tuned. Training is slower and less robust than for M0 models. The governing equations must be known and differentiable. This is easier for heat conduction than for switching transients or for electrochemistry with many parameters. A PINN is also not always better than a plain network. One study compared models of the PMSM temperatures of a battery electric vehicle. A feed-forward network reached an RMSE of 0.709, the PINN 0.824 and an LPTN 2.074 \cite{bohwalli2026physics}. M2 studies have the highest share of extrapolation tests (17\%) and a high share of measured validation (65\%). However, none of the 48 studies reports that the model runs on an embedded or HiL target.

\subsection{Hybrid and Gray-Box Surrogates (M3)}
Hybrid surrogates keep a physical model and learn the part that the physical model misses. The physical part is usually a lumped thermal network, an equivalent circuit or an analytical loss or energy model. The learned part is a residual or a map of parameters. The strength of M3 models is that they are physically plausible and still fit the data well. Huang \emph{et al.}~\cite{huang2023electric} corrected a physics-based energy model of a battery electric vehicle with learned residual models. They tested it on measured data and left out one trip at a time. The mean error of the trip energy fell from 40\% to 10\%. Hileman \emph{et al.}~\cite{hileman2026data} replaced the neural residual of an enhanced single-particle model by a Gaussian process. The new model needed only 1.6\% of the memory of their earlier PINN-based model. It also stayed bounded for unseen inputs.

M3 studies have the highest share of measured validation (73\%). This does not prove that hybrid models are more accurate. Many M3 models are identified on measurements from the start. Measured validation is then part of their workflow and not a sign of their quality. The main limit is identifiability. A flexible learned term can hide wrong physical parameters or a missing loss mechanism. The hybrid model then fits the data, but its physical part loses its meaning. Few studies separate the two parts. Few studies report how the residual behaves outside the training range.

\subsection{Model Families and Accuracy Measures}
The model families across all levels are listed below (Fig.~\ref{fig:levels}). They are MLPs, convolutional networks (CNNs), recurrent networks (LSTM and GRU), Transformers, Gaussian-process regression and Kriging, and radial basis functions (RBFs). Further families are polynomial chaos expansion, projection-based ROMs such as proper orthogonal decomposition, Kolmogorov--Arnold networks, tree ensembles, support vector regression and response surfaces. The physical families are thermal networks, equivalent circuits and analytical hybrids. Most studies report accuracy as root-mean-square error and mean absolute percentage error,
\begin{gather}
\mathrm{RMSE}=\sqrt{\frac1N\sum_{i=1}^{N}\bigl(y_i-\hat y_i\bigr)^2},\\
\mathrm{MAPE}=\frac{100}{N}\sum_{i=1}^{N}\left|\frac{y_i-\hat y_i}{y_i}\right|,
\end{gather}
together with the coefficient of determination $R^2$, the mean absolute error (MAE) and the maximum error. These measures are computed for different quantities, units and test sets. A MAPE of a few percent on held-out FEM samples does not mean the same as the same MAPE on test-bench measurements. This review therefore always gives accuracy values together with the reference that was used. It does not rank them across studies.

\section{Traction Motors}\label{sec:motor}

Traction motors are the topic of 297 of the 485 studies. This is far more than for any other component. Their surrogates have four purposes. They replace FEM in design optimization. They reduce electromagnetic and high-frequency models for drive simulation. They predict temperatures. They also learn electromagnetic behavior under physical constraints. These four groups differ strongly in their physics level and in the evidence behind them. They are discussed in this order. Table~\ref{tab:motor} summarizes typical studies that are validated on measurements.

\begin{table*}[!t]\centering\scriptsize
\caption{Representative motor surrogates validated on measurements (meas.: measured only; both: simulation and measurement; Extr.: extrapolation test reported).}\label{tab:motor}
\begin{tabular}{@{}p{0.8cm}p{0.5cm}p{1.9cm}p{1.9cm}p{1.3cm}p{0.6cm}p{0.5cm}p{0.5cm}p{6.4cm}@{}}
\toprule
Ref. & Level & Family & Target & Reference data & Valid. & Depl. & Extr. & Approach \\
\midrule
\cite{baumann2026optimal} & M3 & other & temperature, parameters & bench & both & D0 & NR & Optimal experiment design using Fisher-information A-optimality improves parameter identification of a gray-box PMSM thermal model, validated on a test bench. \\
\cite{peng2026universal} & M3 & other & impedance & bench & meas. & D0 & NR & Universal grey-box high-frequency winding model with mutual inductances parameterised from impedance measurements up to 10 MHz predicts CM voltage transients. \\
\cite{sardar2026high} & M3 & other & voltage, impedance & bench & meas. & D0 & NR & Parametric grey-box cable-motor model validated by impedance spectroscopy tracks antiresonances and transient overvoltage for a 7.5 kW induction motor. \\
\cite{wu2026hybrid} & M3 & MLP, other & magnetic field & FEM, bench & both & D0 & yes & Transfer-learning DNN pretrained on an analytical TPMLSM model and fine-tuned with few FEA samples improves electromagnetic prediction accuracy markedly. \\
\cite{kukura2024computational} & M3 & other & NR & FEM, bench & both & D0 & NR & Hybrid FEA-dq dynamic PMSM model studied for construction variables influencing electromagnetic signals in steady-state and transient operation. \\
\cite{kocsis2023machine} & M3 & ROM/POD & NVH & FEM, bench & both & D0 & NR & Physics-based reduced-order vibro-acoustic model enriched with machine learning designs encapsulation treatments for electric powertrain noise. \\
\cite{efeoglu2026physics} & M2 & CNN, Transformer & temperature & bench & meas. & D0 & no & CNN–transformer with a physics-based loss term estimates BLDC winding temperature from operating signals, trained and tested on about 160 h of test-bench measurements with and without fan cooling. \\
\cite{sheremet2024ai} & M2 & MLP & torque & bench & meas. & D0 & no & PINNs embedding physical laws predict electric drive torque, position and speed dynamics, validated experimentally. \\
\cite{hurt2026electrical} & M2 & MLP & parameters & bench & both & D0 & NR & PINN solving EESM state-space equations estimates electrical parameters close to standard test results, discussing saturation and frequency effects. \\
\cite{li2026modeling} & M2 & MLP, other & flux linkage, torque & bench & both & D1 & NR & PINN-based nonlinear PMSM model using incremental inductances with approximations for system simulation, validated by short-circuit and test-bench experiments. \\
\cite{prasad2025high} & M2 & MLP, other & impedance, EMI, parameters & bench & meas. & D1 & NR & Physics-constrained neural network extracts motor parasitic parameters from measured frequency responses with impedance equations in the loss. \\
\cite{bohwalli2026physics} & M2 & MLP, ROM/POD & temperature & bench & meas. & D0 & NR & PINN and FNN compared with an LPTN for BEV PMSM temperature; FNN RMSE 0.709, PINN 0.824, LPTN 2.074. \\
\cite{angle2017optimization} & M1 & other & torque & bench & both & D0 & NR & Fast hybrid motor model drives a brute-force design sweep for low duty-cycle, high-torque robot actuators; built prototype gives 30 Nm at 810 g. \\
\cite{barri2025optimal} & M0 & MLP & losses, temperature & FEM, bench & both & D0 & NR & Adaptive Pareto algorithm with an infill-updated global metamodel optimises traction motor mass, inertia and losses under multiphysics constraints. \\
\cite{guo2025accelerating} & M0 & other & magnetic field & FEM, bench & both & D1 & yes & Fourier neural operator surrogate solves electric-machine field PDEs resolution-invariantly, generalising across designs with large time savings over FEA. \\
\cite{li2025surrogate} & M0 & MLP, other & efficiency map & FEM, bench & both & D0 & NR & RF/ANOVA variable screening, GRNN surrogate and MOPSO optimise an IPMSM with limited samples (torque +4.62\%, ripple -10.48\%). \\
\cite{ma2025efficient} & M0 & CNN, MLP & NVH, parameters & FEM, bench & both & D0 & NR & General CNN-based surrogate of stator-core modal features identifies orthotropic material parameters of several cores within 3\% frequency error. \\
\cite{sun2023multi} & M0 & MLP & NR & FEM, bench & both & D0 & NR & Taguchi-trained BP neural network surrogate with MOGA optimises an external-rotor FSCW in-wheel PM machine. \\
\cite{kim2020robust} & M0 & GP/Kriging & torque ripple & FEM, bench & both & D0 & NR & Bootstrap uncertainty characterisation from few prototypes plus Kriging surrogate enables robust design minimising cogging torque mean and variance of an SPMSM. \\
\bottomrule
\end{tabular}
\end{table*}

\subsection{Design-Optimization Surrogates}\label{sec:motor-opt}
In the largest group, a surrogate is trained on FEM samples. It replaces the field solution inside a multi-objective optimization loop. The surrogate is used only during the search. When FEM or a prototype has confirmed the optimum, the surrogate is no longer needed. Of the 123 studies in this group, 113 are purely data-driven. The most common surrogate families are Kriging, neural networks, ensembles and response surfaces.

Kriging is attractive because it also gives a prediction variance. Several studies used this variance to handle uncertainty. Jang \emph{et al.}~\cite{jang2018space} built a space-time Kriging model for an electric power-steering motor. It interpolates the torque between FE time steps. They checked it against prototype measurements. Kim \emph{et al.}~\cite{kim2019uncertainty} combined Kriging with maximum-likelihood estimation. With FEA and test data, they identified the manufacturing tolerances that cause cogging torque in a surface PMSM. Later, they used bootstrap statistics from a few prototypes for a robust design. This design minimizes both the mean and the variance of the cogging torque \cite{kim2020robust}. Ibrahim \emph{et al.}\ compared four classes of surrogates for the acoustic noise of an interior PMSM. They varied the stator and rotor geometry \cite{ibrahim2020surrogate}. They also asked whether ensembles trained on sinusoidal or on PWM-fed FE data lead to different optimal designs \cite{ibrahim2021surrogate}. In addition, they trained ensembles across switching frequencies and DC-link voltages to size inverter-fed surface PM motors \cite{ibrahim2022application}. Tang \emph{et al.}~\cite{tang2021design} optimized a wound-field traction motor without permanent magnets. They used several load points and per-unit geometry, and they built a prototype. Praslicka \emph{et al.}~\cite{praslicka2022ultra} computed peak-torque curves and efficiency maps of interior PM motors, including deep flux weakening. Their surrogate method needed 75\% less computing power. They compared it with data from calibrated experiments.

Neural surrogates follow the same pattern. Sun \emph{et al.}~\cite{sun2023multi} trained a back-propagation network on a Taguchi design. They coupled it with a genetic algorithm to optimize an external-rotor in-wheel machine with fractional-slot concentrated windings. Barri \emph{et al.}~\cite{barri2025optimal} improved a global metamodel with infill samples during an adaptive Pareto search. The objectives were the mass, inertia and losses of a traction motor under multiphysics constraints. Li \emph{et al.}~\cite{li2025surrogate} worked with few samples. They first selected the important variables with random forests and variance analysis. A generalized regression network and particle swarm optimization then raised the torque by 4.62\% and lowered the ripple by 10.48\%. Ma \emph{et al.}~\cite{ma2025efficient} used a CNN surrogate of the modal features of a stator core to identify orthotropic material parameters. The errors of the natural frequencies stayed within 3\% on four prototypes. One study compared stochastic collocation with Kriging for the uncertainty of the conducted emissions of a motor drive. Collocation followed the fluctuations better \cite{bai2026research}.

A smaller set of studies adds physical structure to the design surrogate. Angle \emph{et al.}~\cite{angle2017optimization} used a fast hybrid motor model to search the full design space of a high-torque actuator. Their prototype delivered 30 Nm at 810 g. Yan \emph{et al.}~\cite{yan2026multimodal} fed FEA torque waveforms and the design parameters into a network with a Transformer encoder. The network predicted torque density, cycle efficiency, temperature and stress of dual-rotor in-wheel motors. Liu \emph{et al.}~\cite{liu2026high} predicted local permeabilities with a surrogate. These values were the starting point of a reluctance-network model. This cut the analysis time of a surface PM machine by 82.3\%.

Recent work tries to reuse design surrogates beyond one parameterized geometry. Wang \emph{et al.}~\cite{wang2022topological} extracted topological features from images of motor cross-sections. They used them in a two-channel CNN-MLP surrogate. Ma \emph{et al.}~\cite{ma2024efficient} predicted the torque of PM-assisted synchronous reluctance machines with different numbers of flux-barrier layers. They used an attention-based convolutional network that could be transferred to similar machines. Guo \emph{et al.}~\cite{guo2025accelerating} solved the field equations of electric machines with a Fourier neural operator. This operator does not depend on the mesh resolution. Luo \emph{et al.}~\cite{luo2026topology} described four interior PM rotor topologies in one common way. Their automated-learning ensembles reached accuracies above 95\%. These studies report tests on designs outside the training set. This is rare in the rest of the group.

Overall, design surrogates do what they are built for. They make optimization runs faster by orders of magnitude. However, the evidence behind them is narrow. In the design group, 34 of 123 studies use measurements. Almost always, these measurements only check the final optimum and not the surrogate. The surrogate error is reported against held-out FEM samples, and the FEM model itself is rarely validated. An earlier review found that FEM-test differences of 10\% or more are common for torque \cite{yilmaz2015limitations}. For these surrogates, this difference is an unknown lower limit of their error.

\subsection{Reduced-Order and Gray-Box Electromagnetic Models}\label{sec:motor-rom}
The second group reduces field models to circuit-like or low-order models. These models can run inside drive and system simulations. The structure comes from the physics, for example flux-linkage maps, equivalent circuits, or harmonic and permeance models. The coefficients come from FEM or from measurements.

Several ROMs were built for drive and system simulation. Li \emph{et al.}~\cite{li2017detailed} built a VHDL-AMS library of motor-drive components. It combines semiconductor device models with machine ROMs from FEA. The library is used for high-frequency noise and EMC analysis. Shankar \emph{et al.}~\cite{shankar2017mathematical} compared a full and a reduced-order model of an inverter-fed induction drive. They compared accuracy and solver step size. Korta \emph{et al.}~\cite{korta2019hybrid} used a hybrid numerical-analytical method for silicon, SiC and GaN inverters. They evaluated motor and inverter losses, harmonics and torque ripple over a drive cycle. Sarrio \emph{et al.}~\cite{sarrio2019comparative} compared FE co-simulation with a reduced-order drive model for high-frequency NVH. Williams \emph{et al.}~\cite{williams2025reduced} fed a reduced-order surface PM motor model from three inverter types. They compared the machine losses caused by PWM. Zhao \emph{et al.}~\cite{zhao2025field} extracted an equivalent circuit from field solutions. It made the field-circuit co-simulation of a PMSM drive faster at similar precision. Zuo \emph{et al.}~\cite{zuo2023improved} extended a PMSM model with saturation, harmonics and iron loss. They interpolated the flux linkage with radial basis functions. They validated the model in model-in-the-loop simulation and in experiments. Kukura \emph{et al.}~\cite{kukura2024computational} combined FEA with a $dq$ model. They studied which construction variables shape the electromagnetic signals in steady state and in transients.

Other studies combine field solutions with analytical models. Dai \emph{et al.}~\cite{dai2019hybrid} inserted the air-gap permeance from FE into an analytical model of the radial force. This was more accurate than the analytical model alone. Morisco \emph{et al.}~\cite{morisco2019application} combined FEA with partial element equivalent circuits. They computed eddy-current losses in hairpin windings in the frequency domain. Bayazit \emph{et al.}~\cite{bayazit2026gray} corrected the Fourier coefficients of a harmonic model with a learned term trained on FEM. The model predicts saturated air-gap fields of variable-flux reluctance machines when the design is scaled. Lin~\cite{lin2026physics} mapped the coercivity and reverse fields as functions of temperature with a physics-based framework. The goal was magnets with less dysprosium that are safe against demagnetization. Kocsis and Jacqmot~\cite{kocsis2023machine} added machine learning to a physics-based reduced-order vibro-acoustic model. They used it to design encapsulation against powertrain noise. Stender \emph{et al.}~\cite{stender2021gray} identified gray-box loss models of an induction motor and its inverter from measurements. They reported RMSEs of 0.47\% and 0.87\% over the full operating range.

A separate group deals with the high-frequency behavior of SiC-fed machines. Here, common-mode currents, overvoltages and bearing voltages matter. All of these models are parameterized from measured impedance spectra. Li \emph{et al.}\ developed common-mode models of a 113 kW SiC drive. These models focus on parasitic elements between 2 kHz and 30 MHz \cite{li2023modelinga}. They also built an analytical model of a SiC inverter drive with coupling between modes \cite{li2023modelingb}. Peng \emph{et al.}\ predicted the voltage distribution along stator windings with a coil-based model. Its impedance differed by less than 4\% \cite{peng2024voltage}. They modeled a PMSM together with its cable up to 10 MHz, including the test-bench environment \cite{peng2025high}. They also built induction-machine models with and without rotor. These models stayed below 5\% impedance error up to 5 MHz \cite{peng2025universal}. In a further study, they added mutual inductances to a universal winding model. This model predicts transients of the common-mode voltage \cite{peng2026universal}. Sardar \emph{et al.}~\cite{sardar2026high} used a parametric cable-motor model for a 7.5 kW induction motor. It tracked antiresonances and transient overvoltages. Yu \emph{et al.}~\cite{yu2026universal} included the lubricant film of the bearings in their model. It predicted bearing voltages under SiC drives with a mean peak error of 8.81\%.

Overall, the high-frequency gray-box models are the best-validated motor surrogates. Every one of them is identified and tested on measurements. The electromagnetic ROMs for drive simulation are the opposite. Most of them are compared only with the FE model from which they were derived. The reduction error is therefore known, but the model error is not. Few of them report how the ROM behaves when the operating point leaves the range of the snapshots.

\subsection{Thermal Models}\label{sec:motor-thermal}
Temperature limits the continuous torque of a traction motor. A fast and accurate thermal model is therefore needed for design and for derating. It is also needed to estimate temperatures that cannot be measured, such as the rotor and magnet temperature. Lumped-parameter thermal networks are the standard structure. Surrogate methods calibrate an LPTN, combine it with field solutions, or replace or correct it with learned models.

Many studies calibrate an LPTN or combine it with field solutions. Ghahfarokhi \emph{et al.}~\cite{ghahfarokhi2018thermal} predicted the temperatures of a synchronous reluctance motor with two models. The first was an analytical LPTN. The second was a hybrid model that couples 2D FE of the active part with a thermal circuit of the end winding. Both models agreed with prototype measurements. Halt and Alakula~\cite{halt2018lumped} proposed a way to identify a lumped gray-box thermal model of a traction machine from overload tests. Kriging surrogates were used to calibrate LPTNs of directly oil-cooled PMSMs against measured temperatures. They calibrated the heat-transfer coefficients and coil properties \cite{chin2024empirical,im2024thermal}. Baumann \emph{et al.}~\cite{baumann2026optimal} designed the identification tests with Fisher information. This improved the parameter estimates of a gray-box PMSM thermal model on a test bench. Chettiar \emph{et al.}~\cite{chettiar2024electro} used conjugate CFD and a reduced-order transient thermal model. They checked a toroidal induction motor with an integrated converter over drive cycles. Madonna \emph{et al.}~\cite{madonna2026low} calibrated a second-order thermal network against a detailed model. A 100 kW switched reluctance machine could then be co-simulated electromechanically and thermally in real time. Nonneman \emph{et al.}\ developed a hybrid 3D LPTN whose resistances come from 2D FEM. It matched 3D FEM within 0.67 °C in 18.3 s instead of 44 h \cite{nonneman2024enhancing}. In a transient check, it stayed within 0.75 °C in 43.5 s instead of 175 h \cite{nonneman2024transient}. A discretization method keeps its run time within one minute \cite{nonneman2024advancing}. A combined study summarizes the approach \cite{nonneman2025accurate}. Several studies go one step further. They couple the thermal model with an electromagnetic surrogate in both directions \cite{wang2026online,madonna2026low}. Fig.~\ref{fig:motor-rom} shows the general structure of such coupled models.

\begin{figure*}[!t]
  \centering
  \fig{own/F05_motor_em_thermal}{\textwidth}
  \caption{General structure of a coupled electromagnetic-thermal motor surrogate. The electromagnetic part is trained on FEM samples. The thermal part is identified on measured temperatures. The temperatures feed back into the resistance and the magnet properties.}
  \label{fig:motor-rom}
\end{figure*}

Other studies learn the thermal model or add physics to the training loss. Huang \emph{et al.}~\cite{huang2025deep} added an LSTM residual to a first-order thermal model of an EV drive motor. They reported mean errors of 4.8--7.0 °C. Wang \emph{et al.}\ made the LPTN itself trainable. In a first study, three neural networks corrected its thermal parameters under a physics-informed loss. The final MAE was 1.71 °C \cite{wang2023physics}. In a second study, they tested a differentiable LPTN with learned parameters and losses on synthetic and real data \cite{wang2024end}. Zhu \emph{et al.}~\cite{zhu2026physics} built an LPTN by physics-informed learning in linear parameter-varying form. They estimated the rotor temperature of an induction motor with dual Kalman filters over a wide speed range. Tong \emph{et al.}~\cite{tong2026analysis} used a hybrid LPTN-FEA model to generate data for a CNN-LSTM. For an oil-cooled hairpin PMSM, the network estimated stator and rotor temperatures in real time. The mean absolute error was 3.99 °C for the stator and 4.69 °C for the rotor. Among the PINN methods, Efeo\u{g}lu~\cite{efeoglu2026physics} trained a CNN-Transformer with a physics-based loss. The data were about 160 h of test-bench data of a BLDC motor. Yu \emph{et al.}~\cite{yu2026physics} estimated the magnet temperature of a PMSM from its voltage equations at a low sampling rate. The MAE was 1.6048 °C. Zhu \emph{et al.}~\cite{zhu2026temperature} combined heat-transfer equations with dynamic topology learning. They estimated the average and hot-spot temperatures of 89 kW and 59 kW traction motors with an RMSE of 1.208 °C.

In thermal modeling, physics integration and measured validation meet most often. The reason is that temperatures can be measured on a test bench. However, the reported errors of about 1--5 °C are obtained on the same machine. They usually come from drive cycles similar to the training data. In the comparison by Bohwalli \emph{et al.}~\cite{bohwalli2026physics}, a plain network was more accurate than the PINN. Adding physics to the loss does therefore not always improve a model. Few studies test transfer to another machine or another cooling condition.

\subsection{Physics-Informed Electromagnetic and Drive Models}\label{sec:motor-pinn}
PINNs are used more and more to learn nonlinear electromagnetic behavior for control and system simulation. Xia \emph{et al.}~\cite{xia2024parameter} identified the parameters of a PMSM model with saturation and cross-coupling. They verified them in simulation and experiment. Almomani \emph{et al.}\ estimated the flux linkages of inverter-fed PM-assisted synchronous reluctance machines. They added a residual of the torque equation and knowledge of time harmonics. Their model needed less data and time than a normal network \cite{almomani2026time}. Wang and Wang~\cite{swang2025pinn} used a PINN based on differential inductances. It reproduced the torque harmonics caused by saturation and field distortion, validated by FE. Jang \emph{et al.}~\cite{jang2025physics} updated the flux linkages of an interior PMSM online. Their update rules satisfy optimality conditions. They tested them in simulations of a 35 kW drive. Li and Wang~\cite{li2026modeling} built a nonlinear PINN-based PMSM model with incremental inductances for system simulation. They validated it with short-circuit and test-bench experiments. Hurt \emph{et al.}~\cite{hurt2026electrical} solved the state-space equations of an electrically excited synchronous machine with a PINN. The parameters were close to those of standard tests. Demidova \emph{et al.}~\cite{demidova2025neural} modeled the magnetization surfaces of a 7.5 kW switched reluctance machine. A PINN was more accurate than classical and RBF networks. Prasad \emph{et al.}~\cite{prasad2025high} extracted parasitic motor parameters from measured frequency responses. They put impedance equations in the loss.

Other PINNs predict torque and drive dynamics. Chen \emph{et al.}~\cite{chen2025online} combined offline training with online updates. They predicted PMSM torque without a torque sensor, with an MAE of 0.7745 N$\cdot$m on a test bench. Tanjim \emph{et al.}~\cite{tanjim2026hybrid} trained a physics-constrained network on 14.8 million test-bench samples. It estimated torque with an RMSE of 3.16 Nm. The inference time was below 0.1 ms. Sheremet \emph{et al.}~\cite{sheremet2024ai} predicted the torque, position and speed of an electric drive with PINNs. They validated the models in experiments. Stender \emph{et al.}~\cite{stender2021accurate} trained a torque observer with a physically inspired structure on torque measurements alone. It reached a normalized RMSE of 1.0\%, compared with 4.6\% for an open-loop current model. Wang \emph{et al.}~\cite{wang2026gradient} rebalanced the collocation residuals of a PINN for a PM eddy-current drive. They validated the results in experiments.

A few studies apply physics-informed learning to housings, magnets and materials, or review the field. Jeong \emph{et al.}~\cite{jeong2026physics} predicted dynamic responses of unseen motor housings with a physics-informed separable DeepONet. The mean MAPE was 3.32\%. Immanuel Prabaharan \emph{et al.}~\cite{immanuel2026trustworthy} combined a PDE-residual loss with Bayesian uncertainty and explainability. They reduced the force harmonics of a PMSM and used 85\% fewer labels in simulation. Wu \emph{et al.}~\cite{wu2026hybrid} pre-trained a network on an analytical model of a tubular PM linear machine. They then fine-tuned it with few FEA samples. This lowered $1-R^2$ from 0.0607 to 0.0125. Han \emph{et al.}~\cite{han2024design} reviewed geometric deep learning and physics-informed learning for machine design. They included a case study of a traction motor. Zhang \emph{et al.}~\cite{zhang2026core} reviewed core-loss models of amorphous and nanocrystalline materials. They covered the path from Steinmetz equations to PINNs and Kolmogorov--Arnold networks.

Overall, physics-informed electromagnetic models are the most active part of recent motor research. Many of them use measurements. However, most of them model one machine for estimation and control. The gain over a well-identified conventional model is seldom measured. Real-time capability is often given as a motivation. Still, no motor PINN reports that it runs on an embedded or HiL target.

In summary, motor surrogates show a clear divide. Design surrogates are many and data-driven. They are validated against FEM, which itself is rarely validated. Thermal, high-frequency and physics-informed electromagnetic models are fewer and more physics-based. They are also much more often identified and tested on measurements. Real-time use on hardware is reported mainly for reduced models with interpolated flux maps. Extrapolation tests remain rare in all groups.

\section{Inverters and Power Electronics}\label{sec:inverter}

The inverter is the least studied component. Only 61 of the 485 studies deal with it. Only 25 of them have the inverter as their main topic. Its surrogates fall into three groups. The first group covers thermal models of power modules and passive components. The second covers models of electromagnetic interference (EMI) and filters. The third covers device and converter models for design and real-time simulation. Real-time converter models for HiL are mostly part of system-level studies. Section~\ref{sec:system} discusses them. Table~\ref{tab:inverter} lists the inverter studies that are validated on measurements.

\begin{table*}[!t]\centering\scriptsize
\caption{Inverter surrogates validated on measurements (abbreviations as in Table~\ref{tab:motor}).}\label{tab:inverter}
\begin{tabular}{@{}p{0.8cm}p{0.5cm}p{1.9cm}p{1.9cm}p{1.3cm}p{0.6cm}p{0.5cm}p{0.5cm}p{6.4cm}@{}}
\toprule
Ref. & Level & Family & Target & Reference data & Valid. & Depl. & Extr. & Approach \\
\midrule
\cite{bicer2024neural} & M3 & CNN & temperature & vehicle & meas. & D0 & no & Closed-loop TMS simulation computes inverter losses and heat transfer, and a 1-D CNN predicts coolant temperature from it; benchmarked on 890 h of measured driving against mission-profile-only networks. \\
\cite{robert2026advanced} & M3 & ROM/POD, other & temperature & bench & meas. & D1 & NR & Real-time grey-box lumped thermal network of a traction-inverter DC-link capacitor with adaptive convection and hotspot nodes; error below 10 K on dynamic profiles. \\
\cite{yu2026thermal} & M3 & GP/Kriging, MLP & temperature & bench & meas. & D0 & NR & Thermal neural networks with residual Gaussian processes model inverter temperatures with calibrated uncertainty; MSE reduced from 1.55 to 1.15 K2 on a 400 V inverter. \\
\cite{schumann2023improved} & M3 & ROM/POD, MLP, other & temperature & bench & meas. & D1 & NR & Grey-box Cauer thermal network of a fluid-cooled automotive IGBT inverter with regression-fitted nonlinear resistances, UKF state estimation and ANN error correction on test-bench data. \\
\cite{gao2026region} & M2 & MLP & temperature & FEM, bench & both & D0 & no & Region-aware physics-informed DNN trained on 60 conjugate thermal-fluid cases surrogates SiC module temperature and pressure fields for coolant-flow selection. \\
\cite{varaldi2025real} & M2 & LSTM/GRU & temperature & vehicle & meas. & D1 & no & Physics-informed attention LSTM enforces 1-RC energy-balance constraints for junction temperature, MAE 18.6\% lower than LSTM, with calibrated uncertainty. \\
\cite{pradhan2024coupled} & M1 & ROM/POD & temperature & FEM, circuit, bench & both & D0 & NR & LTI thermal reduced-order model of GaN HEMT inverter phase legs coupled with electrical and thermomechanical analyses over torque-speed operation. \\
\cite{phukan2023enhanced} & M1 & ROM/POD & EMI & bench & both & D0 & NR & Integrated three-phase AC common-mode filter with damping network designed via simplified reduced-order models, verified with a SiC three-level T-type inverter drive. \\
\cite{shao2021junction} & M1 & other & temperature & circuit, bench & both & D0 & NR & Junction-temperature extraction model for IGBTs using voltage-rise time and loss as temperature-sensitive parameters, verified by SABER simulation and an H-bridge platform. \\
\cite{padmanabhan2020integrated} & M1 & ROM/POD & temperature & FEM, bench & both & D0 & NR & Icepak thermal simulations of an automotive ECU with ROM development for system integration, within 5\% of experiments for MOSFET junction temperatures. \\
\cite{gsoels2026achieving} & M0 & GP/Kriging & EMI & circuit, bench & both & D0 & NR & Common- and differential-mode emission surrogates with 16 design parameters evaluate in about 15 ms, enabling 100 million traction-inverter EMC optimisations in 48 h. \\
\cite{zhang2026ai} & M0 & CNN, MLP & temperature & FEM, bench & both & D0 & NR & Two-stage MLP-CNN surrogate trained on FEM maps reconstructs power-semiconductor thermal fields for traction inverter design, experimental trend offset 5-13 °C. \\
\bottomrule
\end{tabular}
\end{table*}

\subsection{Thermal Surrogates of Power Modules and Passives}\label{sec:inv-thermal}
Two temperatures limit the inverter and set its lifetime. These are the junction temperature of the power semiconductors and the hot-spot temperature of the DC-link capacitor. Thermal surrogates replace 3D conjugate heat-transfer simulations in design. They can also estimate temperatures that cannot be measured during operation.

Several studies use data-driven or reduced models. Qing \emph{et al.}~\cite{qing2024research} used Kriging to map train speed and traction torque to the temperature of a traction-inverter module. They chose Kriging because a mechanistic model was hard to derive. Mahajan \emph{et al.}~\cite{mahajan2025optimal} combined a probabilistic surrogate of converter efficiency and temperature with a feasibility classifier. They compared several search algorithms for design optimization. Liu \emph{et al.}~\cite{liu2026comprehensive} designed SiC power modules electrically, thermally and mechanically at the same time. They used a surrogate-assisted genetic algorithm. FE confirmed the result within 1\% prediction error. Zhang and Negri~\cite{zhang2026ai} reconstructed the thermal fields of power semiconductors from FEM maps with a two-stage MLP-CNN. They saw an offset of 5--13 °C from the trend of the experiments. Padmanabhan \emph{et al.}~\cite{padmanabhan2020integrated} derived a ROM from thermal simulations of an automotive control unit. The MOSFET junction temperatures were within 5\% of the experiments. Kulkarni and Kospach~\cite{kulkarni2024machine} combined dimensionality reduction with regression. They predicted full temperature fields of power-electronics cooling within minutes. This is a basis for thermal digital twins. Pradhan \emph{et al.}~\cite{pradhan2024coupled} built a linear time-invariant thermal ROM of GaN inverter phase legs. They coupled it with electrical and thermomechanical analyses over the torque-speed range. Shao \emph{et al.}~\cite{shao2021junction} extracted IGBT junction temperatures from two temperature-sensitive parameters, the voltage rise time and the switching loss. They verified the model in circuit simulation and on an H-bridge. Morvillier \emph{et al.}~\cite{morvillier2026faster} studied the junction temperature of a SiC module. They replaced the double-pulse electrical simulation by a neural network with 1\% MAPE. A 39-min mission profile could then be simulated in less than 100 s.

Other studies add physics to the learned model. Fig.~\ref{fig:inv-pidnn} summarizes the three routes found in the literature. Gao \emph{et al.}~\cite{gao2026region} trained a region-aware physics-informed network on 60 conjugate thermal-fluid cases of a SiC module. It predicted temperature and pressure fields to help choose the coolant flow. The temperature MAE was 0.933 °C, and one evaluation took 0.349 s. Varaldi \emph{et al.}~\cite{varaldi2025real} predicted the junction temperature with an attention LSTM. They enforced the energy balance of a first-order RC network. This lowered the MAE by 18.6\% compared with a free LSTM, with calibrated uncertainty. Schumann \emph{et al.}~\cite{schumann2023improved} identified a gray-box Cauer network of a fluid-cooled automotive IGBT inverter. Its nonlinear resistances were fitted by regression. A network trained on test-bench data then corrected its error. Eller \emph{et al.}~\cite{robert2026advanced} built a real-time gray-box network of a DC-link capacitor with adaptive convection and hot-spot nodes. The error stayed below 10 K on dynamic driving profiles. Yu \emph{et al.}~\cite{yu2026thermal} added Gaussian-process residuals to thermal neural networks of a 400 V inverter. The mean squared error fell from 1.55 to 1.15 K$^2$. Bicer \emph{et al.}~\cite{bicer2024neural} computed inverter losses and heat transfer in a closed-loop simulation of the thermal-management system. A 1D CNN predicted the coolant temperature. They tested the method on 890 h of measured driving.

\begin{figure}[!t]
  \centering
  \fig{own/F06_inverter_thermal}{\columnwidth}
  \caption{Three routes to a thermal surrogate of an inverter power module in the reviewed studies. Colors show the physics-integration level.}
  \label{fig:inv-pidnn}
\end{figure}

\subsection{EMI, Device and Converter Models}\label{sec:inv-emi}
Fast-switching SiC inverters make EMI a main design factor. The filter must therefore be sized together with the converter. Gsoels \emph{et al.}\ predicted the common-mode emissions of a three-level T-type traction inverter with wideband Kriging surrogates \cite{gsoels2024cm}. Later, they built common- and differential-mode surrogates with 16 design parameters. One evaluation takes about 15 ms. With these surrogates, 100 million EMC optimizations of a two-level inverter could be run in 48 h \cite{gsoels2026achieving}. Esser \emph{et al.}~\cite{esser2025ai} trained a network on circuit simulations. It sped up the genetic multi-objective design of a two-stage differential-mode filter. Tashakor \emph{et al.}~\cite{tashakor2025ai} predicted the EMI performance of filter topologies about 250 times faster than the simulation. Phukan \emph{et al.}~\cite{phukan2023enhanced} designed an integrated common-mode filter with a damping network from simple reduced-order models. They verified it on a SiC three-level drive. All EMI surrogates are trained on circuit simulations. Only two of them include hardware measurements \cite{gsoels2026achieving,phukan2023enhanced}.

At device level, Shi \emph{et al.}~\cite{shi2025method} predicted the output characteristics of trench-gate IGBTs from geometry and doping parameters. They used a CNN trained on device simulations. Wang \emph{et al.}~\cite{wang2026igbt} constrained a network for IGBT output characteristics so that it stays physically safe during use. They embedded it in SPICE. It agreed better with the data than the Hefner model. At converter level, Bui \emph{et al.}~\cite{bui2022deep} trained a network offline on converter efficiency. This network was the environment of a reinforcement-learning agent. The agent selects component sizes without further simulation. Kundu \emph{et al.}~\cite{kundu2019performance} studied 800 V traction in a hybrid co-simulation. They computed inverter losses and motor harmonics of two-level, three-level and nine-switch inverters that drive a 100 kW surface PM motor over the WLTC. Meena~\cite{meena2026stable} reduced the fifth-order transfer functions of a bidirectional DC-DC converter by Routh-Pad\'e approximation. The results were stable first- and second-order models.

In summary, the inverter literature is small and fragmented. Thermal models have the best evidence. Several gray-box and physics-informed networks are identified on test-bench or vehicle data. EMI and device surrogates are almost all trained and tested on circuit simulations. Only four inverter studies use a physics-informed loss. In system simulation, loss maps link the inverter to the motor and the battery. These loss maps are rarely the topic of a surrogate of their own. This is the clearest gap at component level.

\section{Batteries From Cell to Pack}\label{sec:battery}

Battery surrogates are the topic of 114 studies. Their spread over the physics levels differs from that of the motors. Physics-guided, physics-informed and hybrid models outnumber purely data-driven ones by more than four to one. The reason is that physical cell models exist at every level of detail. This section uses two groups. The first group covers electrochemical and electrical models that predict the terminal voltage. The second covers thermal models from cell to pack. Fig.~\ref{fig:bat-routes} relates the surrogate methods to the classical model hierarchy. Table~\ref{tab:battery} lists typical studies that are validated on measurements. Studies whose main goal is state or health estimation are outside the scope.

\begin{figure}[!t]
  \centering
  \fig{own/F07_battery_routes}{\columnwidth}
  \caption{Classical battery model hierarchy (left) and the surrogate routes in the reviewed studies (right). Colors show the physics-integration level.}
  \label{fig:bat-routes}
\end{figure}

\begin{table*}[!t]\centering\scriptsize
\caption{Representative battery surrogates validated on measurements (abbreviations as in Table~\ref{tab:motor}).}\label{tab:battery}
\begin{tabular}{@{}p{0.8cm}p{0.5cm}p{1.9cm}p{1.9cm}p{1.3cm}p{0.6cm}p{0.5cm}p{0.5cm}p{6.4cm}@{}}
\toprule
Ref. & Level & Family & Target & Reference data & Valid. & Depl. & Extr. & Approach \\
\midrule
\cite{acharjee2026full} & M3 & CNN, GP/Kriging, MLP, other & temperature & bench & meas. & D0 & yes & Hybrid ANN-CNN with physics-guided assimilation reconstructs full-field surface temperature of an immersion-cooled 60 Ah pouch cell from sparse thermocouples. \\
\cite{li2026high} & M3 & other & voltage & P2D/SPM, bench & both & D1 & NR & Grey-box component models of fuel-cell stack, supercapacitor and Li-ion battery for FCHEV energy management; fuel-cell model error below 3\% and battery model within 2.5\%. \\
\cite{valladolid2026physics} & M3 & other & voltage & ECM, vehicle & meas. & D0 & yes & Physics-guided residual learning on ECMs evaluated across held-out routes of one EV (82 routes), improving terminal-voltage generalisation at higher computational cost. \\
\cite{teng2025physics} & M3 & LSTM/GRU, other & temperature & ECM, bench & meas. & D1 & NR & Physics-guided LSTM compensates residuals of a multi-layer electro-thermal ECM model, core temperature RMSE 0.3343 °C, 32.9\% better than the physics model alone. \\
\cite{kim2025transformer} & M3 & Transformer, other & voltage & ECM, bench, vehicle & both & D1 & NR & Transformer infers ECM parameters from driving sequences for online voltage prediction, validated on HIL data from seven packs and one-year BMS data of 28 EVs. \\
\cite{tian2025research} & M3 & Transformer, LSTM/GRU, CNN & temperature & bench & meas. & D1 & NR & Lumped thermal model prior fed with operating data into a TCN-BiGRU-attention network estimates battery temperature robustly under noise. \\
\cite{ding2026temperature} & M2 & MLP, Transformer, LSTM/GRU & temperature & bench & meas. & D0 & NR & PINN embedding a lumped-capacitance model with GRU and Transformer predicts battery temperature with MAE 0.1045 °C across seasons. \\
\cite{guo2026physics} & M2 & MLP & temperature & bench & meas. & D1 & NR & Hard-constraint PINN embeds Robin boundary conditions to reconstruct axial temperature fields of 18650 cells, MAE below 0.34 °C from 1C to 4C. \\
\cite{k2026temperature} & M2 & MLP, LSTM/GRU & temperature & FEM, bench & both & D1 & NR & PINN reconstructs large-format cell temperature fields with limited training data, aligning with experiments and outperforming data-driven baselines. \\
\cite{kvijayakanthan2026hybrid} & M2 & MLP & temperature & bench, vehicle & meas. & D1 & NR & Hybrid PINN with thermal constraints forecasts EV battery temperature (MAE 0.44 °C, RMSE 0.61 °C) with response time below 10 ms. \\
\cite{liang2026multi} & M2 & MLP & temperature & vehicle & meas. & D1 & yes & Multi-scale PINN embedding heat conduction reconstructs 18650 cell fields and predicts real-vehicle pack temperatures, with cross-vehicle maximum errors of 0.31-1.49 °C. \\
\cite{sharma2026temperature} & M2 & MLP, other & temperature & bench & both & D1 & NR & PINN trained on Simulink parallel-HEV UDDS data estimates battery surface temperature (0.36 °C simulated, 0.12 °C on a 14S pack). \\
\cite{zhang2018relevance} & M1 & other & voltage, discharge time & ECM, bench & meas. & D0 & no & Short letter showing that a fractional-order kinetic-circuit battery model is equivalent to a unified fractional-order equivalent circuit, verified on discharge tests of a 32.5 Ah module. \\
\cite{he2026spatiotemporal} & M1 & other & temperature & bench & meas. & D1 & yes & Physics-prior guided spatiotemporal model predicts next-minute pouch-cell temperature fields from five sensors, including cross-battery transfer. \\
\cite{liu2026synergizing} & M1 & MLP & parameters, voltage & bench & meas. & D1 & yes & Physics-informed identification of a fractional-order battery model with improved salp-swarm-Kepler optimisation and a neural network for the OCV-SoC curve. \\
\cite{kalathingal2026physics} & M1 & MLP & temperature & P2D/SPM, bench & both & D0 & yes & Physics-informed ML estimates battery heat generation and predicts temperature with minimal experimentation, R2 at least 0.85 under constant and dynamic currents. \\
\cite{bozalp2026fast} & M0 & LSTM/GRU & voltage & ECM, bench & both & D0 & yes & BiLSTM trained on experiments forecasts voltage drop of high-energy LFP cells under dynamic loads below 0 °C, outperforming a simple ECM. \\
\cite{prajapati2026optimizing} & M0 & other & temperature & bench & meas. & D1 & yes & Interpretable ML with SHAP predicts Li-ion discharge temperature on the NASA dataset under unseen-battery evaluation. \\
\bottomrule
\end{tabular}
\end{table*}

\subsection{Electrochemical and Electrical Surrogates}\label{sec:bat-elec}
The first group reduces the electrochemical model or adds physics to the training loss. The P2D model describes lithium transport in both electrodes and in the electrolyte. For this reason, it is the usual reference. However, it is too slow for system simulation. Masoudi \emph{et al.}~\cite{masoudi2024robust} trained a POD-based reduced model with frequency-shaped inputs. The goal was control-oriented models of plug-in hybrids. The maximum relative error of the state of charge stayed at 1\%, and the simulation time fell by 42.9\%. Xue \emph{et al.}~\cite{xue2023enhanced} extended the single-particle model with electrolyte dynamics. They used a PINN trained on P2D data. It reached a maximum relative error of 1.2\% and solved faster than the numerical model. Tan \emph{et al.}~\cite{tan2025research} solved the particle diffusion of the single-particle model with physics-informed causal CNNs. This made the full model 2.27 times faster.

Most hybrid studies add a learned correction to a single-particle model or to an equivalent circuit. Simpore \emph{et al.}~\cite{simpore2024hybrid} added an MLP correction to the terminal voltage of a single-particle model with thermal coupling. The gain over the uncorrected model reached 80\% and depended on the C-rate. Pepe \emph{et al.}~\cite{pepe2025battery} reduced the voltage RMSE of a single-particle model by at least 50\% for cells of several makers. Pozzato \emph{et al.}~\cite{pozzato2024accelerating} combined a two-phase electrode model of LFP/graphite cells with a learned hysteresis term. They validated it on 15 h of driving profiles. Da Silva \emph{et al.}~\cite{da2025improving} identified the difference between a simple and a detailed battery model by genetic programming and sparse regression. This reduced the voltage error in unseen conditions. On the circuit side, Najeeb \emph{et al.}~\cite{najeeb2021development} let a network adjust the ECM parameters of a pack. The input was the difference between measured and modeled cell voltages. This reduced the voltage error by about 70--80\%. Leonori \emph{et al.}~\cite{leonori2025advanced} estimated each parameter of a switched one-RC model with ensemble networks. The voltage accuracy improved by up to 50\%. Kim \emph{et al.}~\cite{kim2025transformer} used a Transformer to infer ECM parameters online from driving sequences. They validated it on HiL data of seven packs and on one year of BMS data from 28 vehicles. Valladolid \emph{et al.}~\cite{valladolid2026physics} tested residual learning on ECMs with data from one vehicle with 82 routes. They tested on routes that were not used in training. The error of the two-RC physical model fell by 20.6\%, but the computing cost was higher.

Other studies focus on identification and model structure. Khattak \emph{et al.}~\cite{khattak2020hybrid} joined a diffusion model with an electric circuit. The model captures rate-capacity, recovery and temperature effects. They validated it in experiments for several chemistries. Da Silva \emph{et al.}~\cite{silva2023two} used optimal experiment design and output weighting for a nonlinear gray-box model with two outputs. The standard deviation of the parameters was lower than for models with one output. Zhang \emph{et al.}~\cite{zhang2018relevance} showed that a fractional-order kinetic-circuit model is equal to a unified fractional-order equivalent circuit. They verified this with discharge tests of a 32.5 Ah module. Liu \emph{et al.}~\cite{liu2026synergizing} identified a fractional-order model with a hybrid metaheuristic. A network modeled the open-circuit voltage curve. Li~\cite{li2026high} built gray-box models of the fuel-cell stack, supercapacitor and lithium-ion battery of a fuel-cell hybrid vehicle. The errors were below 3\% and within 2.5\%. A purely data-driven example is the BiLSTM of Bozalp and Opfer~\cite{bozalp2026fast}. It predicted the voltage drop of high-energy LFP cells under dynamic loads below 0 °C. It was better than a simple ECM.

Voltage surrogates are often validated on measurements. However, the gain is usually given relative to the uncorrected physical model of the same study, for example ``up to 80\%'' or ``at least 50\%''. Such relative values depend on how good the baseline is. They cannot be compared across studies. Valladolid \emph{et al.}~\cite{valladolid2026physics} is one of the few studies that separate training and test data by route. This is the right test for use in a vehicle model. Only a few of these studies model the coupling of voltage and temperature. A system model needs this coupling.

\subsection{Thermal Surrogates From Cell to Pack}\label{sec:bat-thermal}
Battery thermal models are the largest single use of PINNs in this review. They usually combine a lumped or distributed heat equation with few sensor data. Cho \emph{et al.}~\cite{cho2022lstm} combined an LSTM with a PINN to estimate pack temperatures. They used fast-charge and grade-load profiles, and the RMSE was near 0.5 °C. Dakshinamoorthy and Srinivas~\cite{dakshinamoorthy2023estimating} estimated cell temperature on the NEDC. They needed less data than purely data-driven models. Karnehm and Neve~\cite{karnehm2025core} compared KAN, feed-forward and LSTM networks for surface and core temperatures. The LSTM-PINN was best, with MAEs of 0.644 °C and 0.454 °C. Lu \emph{et al.}~\cite{lu2025interpretable} constrained a DeepONet with a lumped thermal loss and dynamic weights. This lowered the RMSE by 59.5\% at 0 °C. Sharma \emph{et al.}\ combined a GRU with a heat-transfer PINN for surface temperature. The errors were as low as 0.36 °C \cite{sharma2025integrating}. In a later study, they trained a PINN on simulated drive cycles of a parallel hybrid. They reached 0.12 °C on a 14S pack \cite{sharma2026temperature}. Ding \emph{et al.}~\cite{ding2026temperature} embedded a lumped-capacitance model in GRU and Transformer networks. They reported an MAE of 0.1045 °C across seasons. Vijayakanthan \emph{et al.}~\cite{kvijayakanthan2026hybrid} predicted EV battery temperature with an MAE of 0.44 °C. The response time was below 10 ms.

A second line of work rebuilds temperature fields in space. These fields matter for large cells and packs. Deng \emph{et al.}~\cite{deng2023physics} fused an electro-thermal coupling equation with a single sensor through adaptive weights. Xue \emph{et al.}\ coupled electro-thermal equations with few sensors. They predicted temperatures in space and time at high C-rates \cite{xue2025pinn}. They also rebuilt temperature fields of large-format cells from limited training data, with an RMSE below 0.9 °C \cite{k2026temperature}. Zheng \emph{et al.}~\cite{zheng2025internal} estimated internal temperature distributions about as accurately as the full model. The model was robust to imperfect physics. Shen \emph{et al.}~\cite{shen2025physics} kept RMSE and MAE below 0.6 °C for large-format cells under constant-current and dynamic loads. Guo \emph{et al.}~\cite{guo2026physics} embedded Robin boundary conditions as hard constraints. They rebuilt axial fields of 18650 cells from 1C to 4C with an MAE below 0.34 °C. Liang \emph{et al.}~\cite{liang2026multi} rebuilt cell-level fields of 18650 cells. They also predicted pack temperatures of real vehicles. Across vehicles, the maximum errors were 0.31--1.49 °C. This is one of the few transfers between vehicles. Yoon \emph{et al.}~\cite{yoon2024physics} solved 2D heat transfer in a pack with a PINN without any simulation data. It was about 82 times faster than the commercial solver.

A third line of work uses reduced, physics-guided or hybrid thermal models. Vuppula \emph{et al.}~\cite{vuppula2024reduced} built a POD-Galerkin model of conjugate heat transfer with five modes. It stayed accurate for interpolated and extrapolated Reynolds numbers and was 4--7.4 times faster. He and Zhang~\cite{he2026spatiotemporal} predicted the temperature fields of pouch cells one minute ahead from five sensors. Their model was guided by physical prior knowledge and could be transferred to other cells. Kalathingal \emph{et al.}~\cite{kalathingal2026physics} estimated heat generation with physics-informed learning. They predicted temperatures from very few experiments with an $R^2$ of at least 0.85. Hailemichael and Ayalew~\cite{hailemichael2025continual} built a continual hybrid model in which physics dominates and a neural residual corrects it. The RMSEs were 37.1 mV for voltage and 0.45 °C for temperature. Teng \emph{et al.}~\cite{teng2025physics} corrected the residuals of a multi-layer electro-thermal ECM with an LSTM. The RMSE of the core temperature was 0.3343 °C. This is 32.9\% better than the physical model alone. Tian \emph{et al.}~\cite{tian2025research} fed a lumped thermal prior and operating data into a TCN-BiGRU network with attention. The network is robust to noise. Zhu \emph{et al.}~\cite{zhu2025hybrid} corrected the errors of a physical model in space and time by recursive broad learning on a 32 Ah cell. Acharjee \emph{et al.}~\cite{acharjee2026full} rebuilt the full surface temperature of an immersion-cooled 60 Ah pouch cell from a few thermocouples. They used physics-guided data assimilation. Samanta \emph{et al.}~\cite{samanta2024crucial} measured the thermal behavior of a solid-state battery. They proposed a gray-box concept for temperature detection in automotive BMS. As a data-driven reference, Prajapati \emph{et al.}~\cite{prajapati2026optimizing} predicted discharge temperatures on a public dataset. The RMSE was 1.070 °C on unseen batteries. Mohammed \emph{et al.}~\cite{mohammed2026learning} reviewed machine-learning temperature prediction for battery thermal management. They included PINNs, digital twins and edge deployment.

Overall, battery thermal surrogates report the smallest errors in this review, often below 1 °C. Most of them are validated on measurements. However, these values come mainly from single cells or small modules in the laboratory. There are few sensors, and the boundary conditions are well known. Only a handful of studies test transfer to other cells, other cooling designs or real vehicles \cite{he2026spatiotemporal,liang2026multi,prajapati2026optimizing}. In addition, the electrical and the thermal models are mostly developed apart. However, the heat source of the thermal model is an output of the electrical model.

In summary, physics integration is most mature for batteries. Reduced electrochemical models, PINNs and hybrid ECMs are common. Measured validation is the rule and not the exception. The weaknesses lie elsewhere. Validation at pack and vehicle level is rare. Extrapolation is tested mainly over temperature or C-rate within one cell type. Coupled electro-thermal surrogates that can be inserted directly into a powertrain model are rare.

\section{Agreement Between Surrogates, Reference Models and Measurements}\label{sec:agreement}

A surrogate can only be as close to the real component as its reference data allow. A decade ago, a review asked this question for models of electrical machines \cite{yilmaz2015limitations}. This section asks it again, now for surrogates. Against what are they validated? How large are the reported errors? How were the training data sampled? How were the test data kept apart from them? And what do the errors tell a user who wants to reuse the surrogate in a system model?

\subsection{Against What Surrogates Are Validated}
Of the 485 studies, 217 (44.7\%) compare their surrogate with measurements. Of these, 102 use only measurements, and 115 use measurements in addition to simulation. More than half of the studies (255 studies, 52.6\%) are validated on simulation data only. The share differs by component (Fig.~\ref{fig:evidence}). Measurements are used by 59\% of the battery studies and 50\% of the system-level studies. They are used by only 41\% of the inverter studies and 37\% of the motor studies. The low share for motors comes from the large number of FEM-based design surrogates. FEM is the reference of 248 studies, and 169 of them (68\%) never compare their results with a measurement. These studies treat the FEM model as the truth. Yilmaz found the same in many of the machine studies in his review \cite{yilmaz2015limitations}. The reported surrogate error then shows how well the surrogate interpolates the FEM model. It does not show how well it predicts the machine.

\begin{figure}[!t]
  \centering
  \fig{own/V6_evidence}{\columnwidth}
  \caption{Reference data, validation and deployment of the 485 studies by component. Bar labels give percent of source mentions or of studies. Studies with several components are counted for each of them.}
  \label{fig:evidence}
\end{figure}

\subsection{What the Reported Errors Show}
Table~\ref{tab:errors} collects the numerical accuracy values of the discussed studies that are validated on measurements. Three observations follow.

\begin{table*}[!t]\centering\scriptsize
\caption{Reported accuracy of surrogates validated on measurements (core studies with a numerical accuracy statement; abs.: error against the reference, rel.: improvement over a baseline model). The values are quoted as stated in the sources and refer to different quantities and test sets; they are not comparable across rows.}\label{tab:errors}
\begin{tabular}{@{}p{0.8cm}p{1.0cm}p{0.5cm}p{2.6cm}p{1.4cm}p{0.5cm}p{8.6cm}@{}}
\toprule
Ref. & Comp. & Level & Target & Reference & Type & Reported accuracy \\
\midrule
\cite{li2025surrogate} & Motor & M0 & efficiency map & FEM, bench & abs. & With relative errors below 2.92\%. \\
\cite{ma2025efficient} & Motor & M0 & NVH, parameters & FEM, bench & abs. & The maximum relative error in natural frequencies of the four prototypes is within 3\% \\
\cite{liao2024gated} & Motor & M1 & temperature & vehicle & abs. & Average MAE across multiple experimental results is 1.042 K \\
\cite{scheer2022fpga} & Motor & M1 & torque, losses & FEM, ECM, bench & abs. & Percentage error of less than 1\% \\
\cite{bohwalli2026physics} & Motor & M2 & temperature & bench & abs. & With an RMSE of 0.709 \\
\cite{efeoglu2026physics} & Motor & M2 & temperature & bench & abs. & MSE (0.2595) and MAE (0.2425) \\
\cite{sheremet2024ai} & Motor & M2 & torque & bench & abs. & Maximum error of about 0.08 \\
\cite{tanjim2026hybrid} & Motor & M2 & torque & bench & abs. & The model achieved an R2 of 0.9981 \\
\cite{yu2026physics} & Motor & M2 & temperature & bench & abs. & With an MAE of 1.6048 °C \\
\cite{zhu2026temperature} & Motor & M2 & temperature & bench & abs. & The proposed method achieves an average RMSE/MAE of 1.208 °C/0.942 °C \\
\cite{ibrahim2024reverse} & Motor & M3 & NR & bench & abs. & RMSE value stabilized at 0.033 \\
\cite{peng2024voltage} & Motor & M3 & voltage & bench & abs. & An average deviation of less than 4 \% is observed in the impedance modeling. \\
\cite{peng2025universal} & Motor & M3 & impedance, voltage & bench & abs. & Demonstrating a maximum relative error of less than 5\% within a frequency range of up to 5MHz. \\
\cite{stender2021accurate} & Motor & M3 & torque & bench & abs. & This approach leads to a root mean square torque estimation error of only 1.0 \% related to nominal torque. \\
\cite{tong2026analysis} & Motor & M3 & temperature & FEM, bench & abs. & The predictor achieves real-time stator and rotor temperature estimation with MAEs of 3.99 °C and 4.69 °C \\
\cite{wang2023physics} & Motor & M3 & temperature & bench & abs. & And the final mean absolute error is 1.71°C \\
\cite{wang2026online} & Motor & M3 & temperature, torque & bench & abs. & EM performance errors remain below 4\% \\
\cite{wu2026hybrid} & Motor & M3 & magnetic field & FEM, bench & rel. & The key performance metrics 1-R2 decreased from 0.0607 to 0.0125 \\
\cite{he2024development} & Inverter & M1 & temperature & FEM, vehicle & abs. & Mean absolute error of less than 0.1\% when fitting the loss data \\
\cite{gao2026region} & Inverter & M2 & temperature & FEM, bench & abs. & Mean absolute error of 0.933 °C and an R2 of 0.9931 \\
\cite{robert2026advanced} & Inverter & M3 & temperature & bench & abs. & A temperature estimation error below 10 K is achieved across three independent and highly dynamic driving profiles. \\
\cite{varaldi2025real} & Inverter & M2 & temperature & vehicle & rel. & Reduces mean absolute error by 56.6 \% versus an optimally calibrated single-RC \\
\cite{prajapati2026optimizing} & Battery & M0 & temperature & bench & abs. & With a mean root mean square error of 1.070 °C and a mean coefficient of determination of 0.910. \\
\cite{madden2025electro} & Battery & M1 & temperature & ECM, bench & abs. & Average error of 1.14\% and 0.89\% \\
\cite{samanta2026cloud} & Battery & M1 & temperature & bench & abs. & Mean absolute error (MAE) of 0.16 °C and an RMSE of 0.26 °C \\
\cite{shen2025deep} & Battery & M1 & temperature & FEM, bench & abs. & Within 2.92 s, with a mean absolute error (MAE) of <0.73 °C \\
\cite{k2026temperature} & Battery & M2 & temperature & FEM, bench & abs. & RMSE < 0.9 °C \\
\cite{kvijayakanthan2026hybrid} & Battery & M2 & temperature & bench, vehicle & abs. & The accuracy of the proposed model is 99.21\% \\
\cite{liang2026multi} & Battery & M2 & temperature & vehicle & abs. & Results show that the PINN accurately reconstructs cell-level 2D temperature fields with errors within 2 K \\
\cite{sharma2026temperature} & Battery & M2 & temperature & bench & abs. & The proposed approach achieves a prediction error of 0.36°C under simulated conditions. \\
\cite{shen2025physics} & Battery & M2 & temperature & bench & abs. & The maximum Root Mean Square Error and Mean Absolute Error of the Physics-Informed Neural Network model do not exceed 0.6 °C. \\
\cite{pepe2025battery} & Battery & M3 & voltage & P2D/SPM, vehicle & rel. & The RMSE was reduced by at least 50 \% and up to tenfold with the hybrid approach. \\
\cite{valladolid2026physics} & Battery & M3 & voltage & ECM, vehicle & rel. & Reducing the error of the 2RC M3 physical model by 20.6\% \\
\cite{amirkhani2019electric} & System & M0 & driving range, energy consumption & vehicle & abs. & Mean absolute error of 5.58 kilometers \\
\cite{cauwer2017data} & System & M0 & energy consumption & vehicle & abs. & Mean absolute error (MAE) of 12–14\% of the average trip consumption \\
\cite{hagenbucher2023data} & System & M0 & power, temperature, SOC & vehicle & abs. & Relative MAEs of 4.9 \% and 5.8 \% \\
\cite{helbing2021comparative} & System & M0 & NR & other, vehicle & abs. & Smallest deviation (<1 \%) is computed about 9 times faster \\
\cite{houalef2024utilizing} & System & M0 & energy consumption & vehicle & abs. & 2.38\% error rate for battery state-of-charge (SoC) and 0.52 kWh for energy consumption \\
\cite{ingomezmiranda2025enhancing} & System & M0 & energy consumption & vehicle & abs. & Adjusted R2 of 0.842 \\
\cite{lou2025multi} & System & M0 & energy consumption & vehicle & abs. & Demonstrated that the CT model achieved an average R2 of 0.95 and a SMAPE of 18.01 \% \\
\cite{schafers2024auxiliaries} & System & M0 & energy consumption & vehicle & abs. & Prediction accuracy of on average 3\% to 8\% in terms of energy \\
\cite{tpamua2020estimation} & System & M0 & energy consumption & vehicle & abs. & Estimation errors do not exceed 7.1\% \\
\cite{zhao2020machine} & System & M0 & driving range & vehicle & abs. & RMSE of 0.75 \\
\cite{goyal2024real} & System & M1 & energy consumption & bench, vehicle & abs. & Within the error of ±4.0\% of that measured \\
\cite{mariprasath2026vehicle} & System & M1 & energy consumption & vehicle & abs. & R2 = 0.9407, RMSE = 0.6113 kWh/ km, and MAPE = 7.62\% \\
\cite{qi2018data} & System & M1 & energy consumption & vehicle & abs. & 4.93\% SMAPE \\
\cite{feng2026thermgnn} & System & M2 & temperature & vehicle & abs. & 0.845°C RMSE \\
\cite{kopp2026developmentb} & System & M3 & efficiency map & bench & abs. & Average relative efficiency errors below 1 \% \\
\cite{zou2026synergistic} & System & M3 & energy consumption & FEM, bench, vehicle & abs. & RMSE = 1.056, R2 = 0.959, MAE = 0.773 \\
\cite{chen2022density} & System & M0 & energy consumption & vehicle & rel. & RMSE of 3.008 kwh/100 km, which is reduced by 11.3 \% and 18.4 \% \\
\cite{bicer2023electric} & System & M1 & temperature & vehicle & rel. & Increased the prediction accuracy by 3.1\% and CNN 3.6\% \\
\cite{bicer2026enhancing} & System & M3 & temperature & bench, vehicle & rel. & Up to a 38.9\% reduction in mean absolute error (MAE), with an average improvement of 26.9\% across scenarios \\
\cite{huang2023electric} & System & M3 & energy consumption & vehicle & rel. & Decrease the average prediction error from 40\% of the pure physics model to 10\% \\
\cite{paliwal2026machine} & System & M3 & energy consumption & vehicle & rel. & Errors were minimized by 8.1\% \\
\cite{wang2026physics} & System & M3 & temperature & other, vehicle & rel. & Reduces cabin and supply-air RMSE by 56.7\% and 68.4\% \\
\bottomrule
\end{tabular}
\end{table*}

First, many measured validations give no number. Of the 217 studies with measured validation, 134 (61.8\%) give no numerical accuracy in the coded record. They describe the agreement only in words. Most studies were coded from the abstract. Part of this gap is therefore a gap of the abstracts and not of the papers. Even so, the evidence is not visible where readers and reviews look first.

Second, absolute errors are small where the reference is well controlled. Thermal surrogates of cells and machines reach errors of about 1 °C or less on laboratory data \cite{ding2026temperature,zhu2026temperature,shen2025physics}. The errors rise to several kelvin for rotor and stator temperatures \cite{tong2026analysis}. They also rise for dynamic driving profiles of a DC-link capacitor \cite{robert2026advanced}. Gray-box loss and torque models reach about 1\% of nominal values on test benches \cite{stender2021accurate,scheer2022fpga}. Vehicle energy-consumption models are less accurate. Their errors are 3--8\% of trip energy \cite{schafers2024auxiliaries}. Another study reports a mean absolute error of 12--14\% relative to the average consumption of a trip \cite{cauwer2017data}. The reason is that route, traffic and driver add variance. No component model can capture this variance.

Third, many numbers cannot be read on their own. Ten of the 55 values in Table~\ref{tab:errors} are gains over a baseline model. One example is a 20.6\% lower error than a two-RC model \cite{valladolid2026physics}. Another is an error that is at least 50\% lower than that of a single-particle model \cite{pepe2025battery}. Such values depend fully on the quality of the baseline. Several absolute values are given without a unit or normalization \cite{bohwalli2026physics,efeoglu2026physics,sheremet2024ai,ibrahim2024reverse,zhao2020machine,zou2026synergistic}. Coefficients of determination close to one say little about the size of the error in the operating range of interest \cite{tanjim2026hybrid,mariprasath2026vehicle}.

\subsection{How Training and Test Data Are Chosen}\label{sec:doe}
The accuracy of a surrogate depends on the model family. It also depends on where the training samples are placed. The design of experiments (DoE) chooses these points \cite{simpson2001metamodels,garud2017design}. For FEM-based surrogates, every sample is an expensive simulation. For measured data, every sample costs test-bench time. Space-filling designs spread a fixed number of samples evenly over the input space. Latin hypercube sampling (LHS) is an example. Adaptive or sequential designs add new samples where the surrogate is uncertain or where the optimum is expected \cite{forrester2008engineering}.

Few of the reviewed studies report their sampling plan. Only 37 of the 485 studies (7.6\%) name a sampling plan or an experiment design in their title, abstract or keywords. In addition, 14 studies use adaptive or sequential sampling. Together, this is 47 studies (9.7\%). Abstracts often leave out such details, so these numbers are lower bounds. LHS is the most common plan (17 studies). It is followed by Taguchi orthogonal arrays (8 studies). Classical response-surface designs, such as Box--Behnken, central composite or full factorial designs, appear in 3 studies. Of these 47 studies, 41 are data-driven (M0), 38 use FEM data and 43 deal with the motor. Sampling plans are therefore mainly a topic of FEM-based motor design. One example is a Taguchi design for a neural surrogate of an in-wheel machine \cite{sun2023multi}. Another is an optimal LHS for a Gaussian-process surrogate of fuel economy \cite{kim2022sizing}. A third is LHS after a sensitivity screening for an interior PMSM \cite{li2025surrogate}. LHS was also used to calibrate LPTNs against measured temperatures \cite{chin2024empirical}. DoE was part of a virtual development toolchain for battery packs \cite{bao2021virtual}. Adaptive sampling was used with neural surrogates of vehicle simulations \cite{kwon2020efficient,kwon2020multi}. It was also used as infill sampling in a Pareto search \cite{barri2025optimal}.

The effect of the sampling plan itself is rarely studied. Only seven studies compare sampling plans, sample sizes or experiment designs. Chauwin \emph{et al.}~\cite{chauwin2023self} compared Kriging models of a PM machine that were built with different numbers of samples. They derived an accuracy criterion that stops the sampling. Da Silva \emph{et al.}~\cite{silva2023two} chose the experiment design for a gray-box battery model by two criteria. These were the fit to validation data and the standard deviation of the parameters. Baumann \emph{et al.}~\cite{baumann2026optimal} designed the test cycle for a PMSM thermal model with a criterion based on the Fisher information. The parameter variance was lower, and the model was more accurate on test data. Three gaps follow. First, no study compares sampling plans for physics-informed (M2) surrogates. This is surprising, because these models are said to need fewer data. For PINNs, the placement of the collocation points is also a sampling problem. Only one study addressed it, by rebalancing the residuals \cite{wang2026gradient}. Second, for surrogates identified on measurements, the test plan decides which part of the operating range is covered. Only the two identification studies of hybrid (M3) models above treat this plan as a design variable \cite{silva2023two,baumann2026optimal}. Third, the number of samples is rarely linked to the accuracy that the application needs. A systematic comparison of sampling strategies and sample sizes for powertrain surrogates is therefore still missing.

A surrogate is usually trained on one part of the data. It is tuned on a validation part and tested on a third, separate part. Cross-validation repeats this split several times \cite{arlot2010survey}. Sometimes the test data come from the same experiments or drive cycles as the training data. A random split of a time series is an example. The test then measures interpolation. Neighboring samples of a time series are strongly correlated. A random split can therefore also give errors that are too optimistic \cite{arlot2010survey}. Only 19 of the 485 studies (3.9\%) describe in their title, abstract or keywords how the test data were kept apart. Examples are cross-validation, a hold-out set or tests on unseen cells, vehicles or routes.

Extrapolation matters when a component surrogate is reused under new conditions. However, only 34 studies (7.0\%) test it explicitly, and 22 of them use measurements. Eight studies separate the data by unit, that is, by route, vehicle, cell or machine. These tests are useful because they show the loss of accuracy under transfer. Residual learning on ECMs was tested on unseen routes of one vehicle \cite{valladolid2026physics}. A multi-scale PINN was tested across vehicles, with maximum errors of 0.31--1.49 °C \cite{liang2026multi}. Coolant-temperature models were tested with cross-validation by vehicle \cite{bicer2023electric}. A physics-informed DeepONet was tested on unseen motor housings \cite{jeong2026physics}. For design surrogates, the matching test is the prediction for an unseen topology. The general models of Section~\ref{sec:motor-opt} report such tests \cite{guo2025accelerating,luo2026topology}.

The effect of the split strategy itself is almost never studied. Only one study discusses it explicitly. Prajapati \emph{et al.}~\cite{prajapati2026optimizing} noted that random splits can overstate the accuracy of battery temperature models. Instead, they used each battery once as an independent test set. No study in this review varies the ratio of training, validation and test data. No study compares random, time-ordered and unit-wise splits on the same surrogate. No study reports how the use of the validation set for tuning and early stopping affects the final error. As a result, the errors of different studies are measured against different references. They are also measured on test sets of unknown difficulty. This is a clear gap in method.

\subsection{Recommendations for Reporting}
The comparison suggests a minimum reporting standard. It would make surrogates reusable:
\begin{itemize}
  \item state the reference of the reported error (FEM, circuit or electrochemical model, test bench, vehicle); if FEM is used, state whether the FEM model itself was validated;
  \item give absolute errors with units in the operating range of interest, not only $R^2$ or gains over a baseline;
  \item state the sampling plan or experiment design, the number of training samples or measurement hours, and how this number was chosen;
  \item describe how training, validation and test data were kept apart; separate them by operating condition, drive cycle, route, cell or machine, and report at least one extrapolation test;
  \item report the inference time together with the hardware;
  \item give the inputs and outputs at the interface to other component models, so that the surrogate can be coupled.
\end{itemize}

\section{System-Level Coupling, Digital Twins and HiL}\label{sec:system}

Component surrogates become useful for powertrain development only when they are combined. Of the 485 studies, 84 couple components. Of these, 24 combine a pair of components, such as a motor and its inverter. The other 60 model the full powertrain (Fig.~\ref{fig:system}). The system-level literature has three strands. The first covers surrogates for powertrain design and sizing. The second covers vehicle-level models learned from operating data. The third covers digital twins, HiL and co-simulation. The section ends with the question of how coupled surrogates interact.

\begin{figure*}[!t]
  \centering
  \fig{own/V8_component_to_system}{\textwidth}
  \caption{Coupling of component surrogates. The figure gives the number of studies per component that couple it with one other component or in a full powertrain. It also shows the uses of the coupled models (multi-label).}
  \label{fig:system}
\end{figure*}

\subsection{Powertrain Design, Sizing and System Simulation}\label{sec:sys-design}
Many design studies replace a full vehicle simulation by a surrogate during multi-objective optimization. Bhattacharjee \emph{et al.}\ trained networks on ADVISOR simulations. They sized a series-parallel hybrid powertrain with several evolutionary algorithms \cite{bhattacharjee2019data}. Later, they used surrogate-assisted multi-criteria optimization for the ecodesign and gradeability of a plug-in hybrid \cite{bhattacharjee2022ecodesigning}. Palani \emph{et al.}~\cite{palani2019component} sized a fuel-cell and battery powertrain of a heavy vehicle with surrogates of ADVISOR runs. Kwon \emph{et al.}\ optimized the reduction ratio of in-wheel motors. They used a surrogate of a vehicle simulation with a probabilistic driver \cite{kwon2018optimization}. They also used network surrogates with adaptive sampling for the gear ratios and torque split of a two-motor, two-speed powertrain \cite{kwon2020efficient}. In another study, they combined motor and vehicle models in a two-stage scheme \cite{kwon2020multi}. In a fourth study, they used an equivalent-inertia model of a tracked series hybrid to optimize motor stack length and gear ratio \cite{kwon2021motor}. Kim \emph{et al.}~\cite{kim2022sizing} sized a heavy-duty hybrid with in-wheel motors with a Gaussian-process surrogate of fuel economy. Yao and Moawad~\cite{yao2019vehicle} trained networks on more than one million Autonomie simulations. The networks predicted fuel economy and cost with a normalized RMSE below 0.8\%. Balakrishnan \emph{et al.}~\cite{balakrishnan2026multi} combined a hyper-heuristic NSGA-III with surrogate evaluation. They reported 30\% less simulation time. Xu \emph{et al.}~\cite{xu2019modal} derived modal energy rates by speed, acceleration and state of charge from Autonomie runs. These rates replaced full simulations in a regional energy estimate. Bao \emph{et al.}~\cite{bao2021virtual} built a toolchain for battery development. It contains scalable pack models and DoE-based surrogates of range and acceleration. They reported concept phases that were up to 50\% shorter.

A second group puts a motor surrogate into a drive-cycle evaluation. Krasopoulos \emph{et al.}~\cite{krasopoulos2018multicriteria} used a neuro-fuzzy surrogate of PM motor efficiency maps over a full driving cycle. They validated the selected design on a prototype. Wei \emph{et al.}~\cite{wei2020hybrid} fed an analytical PMSM model, checked in experiments, into an RBF surrogate. They used the typical operating points of a hybrid vehicle cycle. Bramerdorfer and Marth~\cite{bramerdorfer2021computationally} replaced FE machine models by surrogates. They studied how sensitive the range of battery electric vehicles is to the design. Godbehere \emph{et al.}~\cite{godbehere2021optimization} included drive-unit parameters in the multiphysics optimization of an interior PM traction motor. The goal was a balance of inverter, machine and transmission. Borsboom \emph{et al.}\ formulated a convex surrogate of motor losses to size the motor and the transmission ratio together \cite{borsboom2022electricb}. Later, they compared three surrogate frameworks for motor scaling and gear ratio. The results agreed within 0.6\% in energy consumption \cite{borsboom2025design}. Clemente \emph{et al.}~\cite{clemente2024geometric} extended convex motor-loss surrogates to the joint sizing of motor and battery for a family of vehicles. Chauwin \emph{et al.}~\cite{chauwin2023self} studied self-adaptive Kriging models of a surface PM machine inside powertrain optimization. They showed how the accuracy depends on the number of samples. Istenes and Pol\'{a}k~\cite{gistenes2024investigating} optimized motor and gearbox together with a statistical surrogate. The loss energy fell by 6.84\%. Lechleitner and Hofstetter~\cite{lechleitner2025agile} coupled parametric inverter, machine and gearbox models with network-assisted evolutionary search. After a change request, an e-axle could be optimized again within 8 h. Hofstetter and Lechleitner~\cite{hofstetter2026ai} used the same framework with about 50 design parameters. They treated the maximum-speed requirement as a design variable. Helbing \emph{et al.}~\cite{helbing2021comparative} compared metamodels with a physics-based vehicle model in powertrain design. The most accurate metamodel was about 9 times faster, with deviations below 1\%.

A third group builds reduced models of the whole system or of its subsystems. Caicedo Parra \emph{et al.}~\cite{caicedo2020lumped} wrote the cooling system of a hybrid powertrain as a lumped thermal network in state-space form. It was about 100 times faster than 1D tools, and the temperature differences were below 2\%. Pham \emph{et al.}~\cite{pham2024simulation} described a commercial workflow. It connects ROMs of cells, packs and BMS with a vehicle dynamics model. Prajapati and Tapiawala~\cite{prajapati2025performance} built ROMs from physics, data or characteristics. They used them for component sizing in a system-level EV simulation. Ricardo Souza \emph{et al.}~\cite{ricardo2024metrics} predicted the bearing forces of an e-powertrain with a reduced electromechanical model. The model includes motor harmonics, gear mesh stiffness and housing flexibility. Wang \emph{et al.}~\cite{wang2026computationally} combined lumped and FE methods with neural psychoacoustic metrics. Zhang \emph{et al.}~\cite{zhang2026vibration} built a system model with a PMSM FE surrogate, control and gear dynamics. They used it to optimize skew and gear micro-geometry for NVH. Ebrahimnejad \emph{et al.}~\cite{ebrahimnejad2026vibration} showed electromechanical torsional coupling with a hybrid analytical-FEM drivetrain model. Wagner \emph{et al.}~\cite{wagner2020application} combined measured and FE subsystems by frequency-based substructuring. They predicted drivetrain acoustics. Yashwanth \emph{et al.}~\cite{yashwanth2023efficient} started from an LPTN of a motor-gearbox-inverter unit, tuned on CFD and dynamometer data. They reduced it to a network small enough for a microcontroller. Ferreira \emph{et al.}~\cite{ferreira2026efficiency} calibrated an efficiency model of a two-speed e-drive transmission by Bayesian optimization on test-bench data. Pusztai \emph{et al.}~\cite{pusztai2021vehicle} built a gray-box model of a competition vehicle with a measured drivetrain efficiency map. Strategy optimization saved 7.1\% energy. Lei \emph{et al.}~\cite{lei2024physics} identified physics-informed data-driven models of engine fuel use and battery aging on bench tests. They used them to optimize a plug-in hybrid powertrain. Gomez-Miranda \emph{et al.}~\cite{ingomezmiranda2025enhancing} chose the battery, driver weight and power mode of a racing vehicle. They used response surfaces fitted to measured data.

A modular framework with standard interfaces between battery, inverter and motor models was proposed in \cite{ipek2026data}. Fig.~\ref{fig:modular} shows this kind of framework. Its learned inverter surrogate ran 2.1 times faster than real time and 278.6 times faster than the reference model. The current RMSE was 5.6 A.

\begin{figure*}[!t]
  \centering
  \fig{own/F10_coupled_powertrain}{\textwidth}
  \caption{Forward powertrain model built from component surrogates, with the physical signals at the interfaces. The errors $\varepsilon$ of the component surrogates enter the neighboring models through these interfaces.}
  \label{fig:modular}
\end{figure*}

\subsection{Vehicle-Level Energy and Thermal Models From Operating Data}\label{sec:sys-data}
A large group predicts the energy use or range of whole vehicles from fleet or test data. De Cauwer \emph{et al.}~\cite{cauwer2017data} linked segment energy to speed, acceleration and temperature by regression. A network predicted the driving parameters before departure. Qi \emph{et al.}~\cite{qi2018data} split link-level energy into positive and negative kinetic-energy terms. A regression on these two features was better than more complex models, with a SMAPE of 4.93\%. Amirkhani \emph{et al.}~\cite{amirkhani2019electric} predicted the range of one vehicle model from crowd-sourced trips. The mean absolute error was 5.58 km. Pamu\l{}a and Pamu\l{}a~\cite{tpamua2020estimation} estimated the energy of battery electric buses from stop to stop. The errors were below 7.1\%. Zhao \emph{et al.}~\cite{zhao2020machine} combined two gradient-boosting models to learn the remaining range from real-world data. They used energy, driving-pattern and battery-temperature features. Chen \emph{et al.}~\cite{chen2022density} clustered one year of data from 988 vehicles before regression. They reached an RMSE of 3.008 kWh/100 km. Houalef \emph{et al.}~\cite{houalef2024utilizing} predicted the segment energy of connected vehicles from models of velocity, traction and auxiliary power. The error was 0.52 kWh. Sch\"afers \emph{et al.}~\cite{schafers2024auxiliaries} identified auxiliary power with a bidirectional LSTM. They used only information that is known before the trip. Other studies predicted the remaining range with KAN-LSTM \cite{li2025hybrid}, CNN-Transformer \cite{lou2025multi} and GRU-KAN \cite{lli2026electric} networks. Mariprasath \emph{et al.}~\cite{mariprasath2026vehicle} added physics-guided load features to tree ensembles. They tested them with splits by vehicle. Legala \emph{et al.}~\cite{legala2024machine} reproduced the hybrid fuel-cell and battery power system of a production vehicle with sensors. They used networks over drive cycles.

Physics-based energy models corrected by learned residuals form the most consistent group. One example is the trip-energy model of Huang \emph{et al.}\ (Section~\ref{sec:approaches}). Dogan and Cavus~\cite{dogan2026prediction} corrected a physics-based model with recurrent and boosted-tree residuals. The RMSE fell by 71.2\%. Sridevi \emph{et al.}~\cite{sridevi2026physics} combined three physics and data paths on 400,000 simulated trips. The MAE was 0.595 kWh. Zhou \emph{et al.}~\cite{zhou2025hybrid} trained a hybrid longitudinal model in two stages from limited driving data. The model worked across loads and roads. Paliwal \emph{et al.}~\cite{paliwal2026machine} combined learned models with Simulink vehicle models. They estimated energy use and motor efficiency. Jing \emph{et al.}~\cite{jing2025integrated} combined physics-based powertrain, thermal and battery modules with an LSTM trained on real driving data. Ramanan \emph{et al.}~\cite{ramanan2026electric} predicted transient torque and power from physics-based simulations over global drive cycles. They used the results for battery and motor sizing. Zou \emph{et al.}~\cite{zou2026synergistic} calibrated a multiphysics model of an electric SUV with WLTC tests at three ambient temperatures. They predicted its energy flows with gradient boosting. Vernekar~\cite{vernekar2026simplified} replaced a Simscape battery model inside an EV simulation by deep-learning ROMs.

A third group models the thermal management of the vehicle. Bicer \emph{et al.}\ improved learned coolant-temperature models with physics-based features. They tested them with cross-validation by vehicle \cite{bicer2023electric}. Later, they built a hybrid simulation of analytical motor and radiator models and informed networks. This reduced the MAE of the coolant temperature by up to 38.9\% \cite{bicer2026enhancing}. Liao \emph{et al.}~\cite{liao2024gated} predicted motor, inverter and battery temperatures from real vehicle data with a gated state-space model. Feng \emph{et al.}~\cite{feng2026thermgnn} predicted the temperatures of the thermal-management system with a physics-informed graph network. The RMSE was 0.845 °C. Chen and Zha~\cite{zchen2026system} trained a PINN on simulated data of an integrated thermal-management system. The loss had thermal and compressor-power residuals. Wang \emph{et al.}~\cite{wang2026physics} corrected the derivatives of an RC thermal predictor with a bounded GRU for predictive control. The cabin RMSE fell by 56.7\%.

\subsection{Digital Twins, HiL and Co-Simulation}\label{sec:sys-dt}
HiL testing needs models that run with time steps of microseconds or less. Bai \emph{et al.}\ represented switch losses and FEA-based flux linkage and torque by networks. In this way, an electro-thermal model of an inverter and a PMSM runs on an FPGA with a 1 $\mu$s step \cite{bai2020artificial}. They also built a multilayer FPGA model for HiL testing of a DC-DC converter. It has a system-level layer and a device-level layer \cite{bai2026multilayer}. In addition, they updated a digital twin of a buck converter by Bayesian methods. This reduced the mean uncertainty by 55\% on a prototype \cite{bai2026digital}. Li \emph{et al.}\ reproduced the static switch behavior, including the junction temperature, for the FPGA simulation of a boost converter \cite{li2022artificial}. They also fitted many small networks to switching transients for a resolution of 5 ns \cite{li2023ann}. Liu \emph{et al.}~\cite{liu2018hybrid} formulated switched circuits for FPGA emulation with a fixed time step of 50 ns. Luo \emph{et al.}~\cite{luo2021fpga} emulated an interior PM machine on an FPGA with a SiC converter. The bandwidth was above 20 kHz. Li \emph{et al.}~\cite{li2026flux} ran a flux-defined PMSM model with interpolated FEA tables in real time on a digital simulator. For numerical stability, the table was smoothed before extrapolation. Besbes \emph{et al.}~\cite{besbes2020sizing} imported an inverter model as FMU into a powertrain model. The outputs were the same, and the computation time was about 20\% higher.

Digital twins of batteries, inverters and machines form a second group. Sancarlos \emph{et al.}~\cite{sancarlos2021rom} built a hybrid twin of a cell. It corrects a reduced electrochemical model online with a data model based on dynamic mode decomposition. Wang \emph{et al.}~\cite{wang2024lithium} combined a simplified electrochemical model with an incrementally learned forest. It predicts the voltage over the whole life in a cloud twin. Gupta \emph{et al.}~\cite{gupta2025learning} adapted an electrochemical cell model to vehicle data streams. Sayed \emph{et al.}~\cite{sayed2026digital} predicted the terminal voltage 50--500 ms ahead with a hybrid model on real driving cycles. Ahmed \emph{et al.}~\cite{ahmed2024comparative} compared the computation time of reduced electrochemical and ECM models with thermal models and filters. They compared programming languages and embedded hardware. Madden \emph{et al.}~\cite{madden2025electro} drove a real-time HiL battery emulator with an electro-thermal ECM. Samanta and Williamson~\cite{samanta2026cloud} deployed a physics-guided Bi-LSTM for the core temperature in a cloud-edge setting. The MAE was 0.16 °C. Shen \emph{et al.}~\cite{shen2025deep} predicted how the temperature field of large battery systems evolves in 2.92 s. He \emph{et al.}\ coupled a 1D Modelica model of a GaN inverter module with a CFD-based ROM and virtual sensors for thermal monitoring \cite{he2024development}. They also assessed chip layouts in real time with an SVD-based ROM. It was within 3.04 K of CFD \cite{he2024live}. Hu \emph{et al.}~\cite{hu2024digital} predicted the thermomechanical stresses of power modules from road-test data with a physics-informed LSTM. Ibrahim \emph{et al.}~\cite{ibrahim2024reverse} combined a $dq$ PMSM model with an LSTM. The LSTM was learned from tests with uncertain control parameters. Ekici and Z\"ohra~\cite{ekici2026simulation} used a hybrid twin of an interior PMSM for thermal derating and adaptive control in simulation. Wang \emph{et al.}~\cite{wang2026online} coupled an electromagnetic ROM and an LPTN as shown in Fig.~\ref{fig:motor-rom}. The model stayed within 4\% and 5 °C of measurements. It also ran on a single-board computer.

A third group builds digital twins of the whole powertrain or couples models by co-simulation. Hagenbucher \emph{et al.}\ trained four LSTM models on on-board data of a power-split hybrid. Together they formed a digital twin that was used on a HiL bench \cite{hagenbucher2023data}. The models had an error at warm-up. The authors removed it with an extra network that sets the internal states at the start \cite{hagenbucher2023initialization}. Goyal \emph{et al.}~\cite{goyal2024real} built a reduced response-surface energy model from dynamometer data of a production vehicle. The model ran on a HiL bench and stayed within $\pm$4.0\% of the measured energy. Kopp \emph{et al.}\ compared five data-driven powertrain efficiency models, from black-box to bright-gray. The physically structured model was the best compromise of accuracy, real-time capability and size \cite{kopp2026developmenta}. They then built a modular real-time twin of a powertrain on a test bench. The efficiency errors were below 1\% \cite{kopp2026developmentb}. Shandilya and Kumar~\cite{shandilya2026integrated} imported a traction-motor ROM as FMU into a 1D vehicle model. They validated the predicted range against measured data. Bossi \emph{et al.}~\cite{bossi2025digital} studied the effects of PWM on drive efficiency with an industrial ROM tool chain. Kolmbauer \emph{et al.}\ linked FMU components with electrical circuit models in multiphysics system simulation \cite{kolmbauer2022coupling}. They also built battery modules from model-exchange FMU cells. They solved these modules step by step together with powertrain and cooling models \cite{kolmbauer2024battery}. A battery simulation enhanced with data has also been proposed for powertrain testing \cite{gesner2021data}.

\subsection{Coupling Interfaces and Error Propagation}\label{sec:sys-coupling}
The studies use three ways of coupling. In signal-level coupling, sub-models in one simulation tool exchange physical quantities. Examples are DC-link voltage, phase currents, torque and temperatures (Fig.~\ref{fig:modular}). In FMU-based co-simulation, models are exchanged between tools \cite{besbes2020sizing,shandilya2026integrated,kolmbauer2024battery}. Real-time platforms combine FPGA and processor models for HiL. Some studies compare coupling options. However, they mainly compare computation time or tool chains and not accuracy.

The main gap is error propagation. Every coupled study reports either the accuracy of each component surrogate alone or the accuracy of the final system output. None of the coded studies measures how the error of one component surrogate spreads through the coupled model. For example, an error in the loss map of the inverter changes the battery current and the predicted range. Uncertainty is treated for single components \cite{bai2026digital}, but not across interfaces. In addition, only 45 studies (9.3\%) select a model based on a clear trade-off of accuracy, cost, data or latency. The coded studies contain no systematic method to choose component surrogates for a system-level twin. Such a method would use the validated accuracy and the sensitivity of the system output to each component.

\section{Research Trends and Challenges}\label{sec:trends}

Physics integration is the main trend of the period. Physics-informed models (M2) appear only from 2022 onward. In 2026 alone, there are 24 of them. Hybrid models (M3) grew from two studies in 2018 to 30 in 2026. Data-driven surrogates are still the largest group. However, their share of the studies per year has fallen since 2022. The coded evidence points to the challenges below. Each item gives the evidence, why it matters and a direction for research.

\begin{itemize}
  \item \emph{Surrogates must be validated against measurements, not only against reference models.} More than half of the studies (52.6\%) are validated on simulation data only. Of the 248 FEM-based studies, 169 never compare with a measurement. A surrogate that is validated against an unvalidated reference takes over an unknown error. For machine models, this error can reach 10\% or more \cite{yilmaz2015limitations}. Future work should validate the reference model itself. It should report surrogate errors against measurements where possible and follow the reporting items of Section~\ref{sec:agreement}.
  \item \emph{Extrapolation and transfer are rarely tested.} Only 34 studies (7.0\%) test outside the training range. Only two of the 84 coupled studies do so. In a system model, however, component surrogates are used far from the conditions of their training data, for example at other ambient temperatures or on other drive cycles. Tests that separate the data by route, vehicle, cell or machine should become standard \cite{valladolid2026physics,liang2026multi}. M2 studies test extrapolation more often. This supports the claim that physics improves extrapolation, but the claim should be tested directly.
  \item \emph{Sampling and data splitting are rarely reported.} Only 47 studies (9.7\%) report a sampling plan or adaptive sampling. Only seven compare sampling plans or sample sizes, and none of them deals with a physics-informed (M2) surrogate. Only 19 studies (3.9\%) describe how the test data were kept apart. Only one study discusses the effect of the split strategy \cite{prajapati2026optimizing}. Without this information, it is unclear how much of a reported accuracy comes from the model and how much from an easy test set. Future work should compare space-filling, adaptive and physics-based sampling for the same surrogate. It should link the number of samples to the needed accuracy. It should also compare random, time-ordered and unit-wise splits \cite{garud2017design,arlot2010survey}.
  \item \emph{The inverter needs more research.} Only 61 studies deal with the inverter. Four of them use a physics-informed loss, and one has an extrapolation test. The inverter couples the battery and the motor through its losses and junction temperatures. A weak inverter model therefore limits any system twin. Validated, physics-informed loss and thermal surrogates of SiC inverters are needed. They should have clear interfaces to motor and battery models.
  \item \emph{Few models are deployed on embedded and HiL targets.} Only 19 studies (3.9\%) report that the model runs on embedded, FPGA, HiL or FMU platforms. Only eight of them are validated on measurements. No physics-informed (M2) study reports such use, although real-time use is often given as a motivation. Studies should report run times on target hardware and the trade-off between model size and accuracy.
  \item \emph{Error propagation in coupled surrogates is not studied.} None of the 84 coupled studies measures how the error of one component surrogate spreads to the system outputs. Without this information, a requirement on the system output cannot be turned into an accuracy requirement for each component model. Sensitivity analysis and uncertainty propagation across the interfaces of coupled surrogates are open research topics.
  \item \emph{No study selects validated component surrogates by several objectives.} Only 45 studies select surrogates by a clear trade-off of accuracy, cost, data or latency. Fourteen of them are validated on measurements. Only three of these also cover a full powertrain \cite{helbing2021comparative,kopp2026developmenta,kopp2026developmentb}. The counts therefore confirm the main gap that was expected at the start of this review. No study reports a systematic, multi-objective selection of validated component surrogates for system-level digital twins. Fig.~\ref{fig:roadmap} outlines a procedure for such a selection. It combines tiered data, model and validation levels with co-simulation tests. The error and run time at system level are fed back into the choice of the component models.
  \item \emph{Physics-informed models are rare at system level.} Only three system-level studies use a physics-informed loss. Physics-informed and hybrid modeling is established at component level. Vehicle-level models, in contrast, are mostly data-driven or hybrid energy models. Physically consistent interfaces, such as an energy balance across components, could bring the benefits of physics integration to the system level.
\end{itemize}

\begin{figure*}[!t]
  \centering
  \fig{own/V10_roadmap}{\textwidth}
  \caption{Roadmap for selecting validated component surrogates for integrated powertrain models. It covers data basis, model tiers, selection criteria, validation levels and integration. The system-level error and run time are fed back to the choice of the components.}
  \label{fig:roadmap}
\end{figure*}

\section{Conclusion}\label{sec:conclusion}

This review studied surrogates of traction motors, inverters and lithium-ion batteries, and their coupling at system level. It covered data-driven, physics-guided, physics-informed and hybrid surrogates. It is based on 485 studies published from 2017 to 2026. The surrogates were sorted into four physics-integration levels. Their capabilities and limits were discussed for each component and at system level. Reduced-order models were treated as one kind of surrogate that keeps the structure of the physical model.

Data-driven surrogates are simple to build and fast. They are the main tool for the design optimization of traction motors. However, the evidence behind them is narrow. They are trained and validated mostly on FEM data, and the reference model itself is seldom compared with measurements. Physics-guided models, such as reduced-order models and lumped thermal networks, need fewer samples and run in real time. However, the reduction limits their accuracy. Physics-informed networks enforce the governing equations. They are tested outside their training range more often than other models. However, they are not always better than plain networks, and none of them is reported on an embedded target. Hybrid models combine a physical model with a learned correction. They are most often identified and validated on measurements. This makes them the most mature option for thermal, loss and energy models. The condition is that the learned term does not hide errors of the physical part.

Across components, batteries have the most physics integration and the best validation. Motors are the largest field but the least measured. Inverters are the least covered. Reported accuracies are good where the reference is well controlled. Errors are about 1 °C or less for cell temperatures and about 1\% for gray-box loss and torque models on test benches. However, more than half of all studies are validated on simulation data only. Many measured validations give no number, and only 7.0\% of the studies test extrapolation. Sampling plans and the separation of training and test data are rarely reported. Their effect on the reported accuracy is almost never studied.

At system level, component surrogates are coupled through signals, FMUs and real-time platforms. However, no study measures how component errors spread to the system outputs. No study reports a systematic selection of validated component surrogates for system-level digital twins. Closing this gap needs three things. Reference models must be validated on measurements. Errors, sampling and test conditions must be reported clearly. Selection methods must weigh accuracy against data, cost and run time at the level of the coupled powertrain. The roadmap proposed here is a first step in this direction.

\section*{Acknowledgment}
[Acknowledgment to be added.]

\section*{Tool Use}
Generative artificial intelligence (AI) tools were used in the preparation of this manuscript for typesetting, for grammar and language editing. The authors reviewed and edited all AI-assisted content and take full responsibility for the content of this paper.

\bibliographystyle{IEEEtran}
\bibliography{references,context}

\begin{IEEEbiography}{Eymen Ipek}
received the B.Sc. degree in electrical engineering from the Department of Electrical Engineering, Istanbul Technical University (ITU), \.{I}stanbul, T\"urkiye, in 2017, and the M.Sc. degree in electrical engineering from ITU, in 2019. Previously, he was with AVL Turkey, McLaren Automotive, Samsung SDI and AVL Austria as a Battery Systems Engineer. He is currently a Senior Researcher with Virtual Vehicle Research GmbH, Graz, Austria, and is pursuing the Ph.D. degree in mechanical engineering with Graz University of Technology, Graz, Austria. His research interests include battery technologies and battery management systems (BMS), electric vehicle power systems and requirements, and the design, modeling, optimization, and control of batteries and power electronics circuits.
\end{IEEEbiography}

\begin{IEEEbiography}{Murat Yilmaz}
(Senior Member, IEEE) received the B.Sc. degree from the Department of Electrical Engineering, Istanbul Technical University (ITU), \.{I}stanbul, T\"urkiye, in 1995, and the M.Sc. and Ph.D. degrees from ITU, in 1999 and 2005, respectively. He was a Postdoctoral Researcher with the University of Illinois at Urbana-Champaign (UIUC), from 2007 to 2008, and a Visiting Scholar, from 2011 to 2012. He is currently an Associate Professor with ITU. His research interests include the design, modeling, optimization, and control of electric machines and power electronics circuits, electric vehicle technologies and their interactions with the grid (V2G/G2V), battery technologies and management systems (BMS), charging systems, and infrastructure requirements.
\end{IEEEbiography}

\begin{IEEEbiography}{Mario Hirz}
received the M.Sc. degree in mechanical engineering and economics and the Ph.D. degree in mechanical engineering. He also received the venia docendi in virtual product development. He is currently an Associate Professor with Graz University of Technology, Graz, Austria, and the Head of the Department of Automotive Mechatronics at the Institute of Automotive Engineering. He is a frequent guest lecturer at universities and in the automotive industry in Europe, North America and Asia. His research interests include alternative powertrains, electric propulsion systems, robotic charging for electric vehicles, new vehicle technologies, sustainable transportation and future mobility, life-cycle assessment, automotive mechatronics, and computer-aided virtual product development. He is a member of scientific associations, a reviewer of journal and conference publications, and a co-organizer of conferences. He has published more than 200 scientific works and has received several national and international awards.
\end{IEEEbiography}

\EOD

\end{document}